\documentclass[11pt,a4paper]{article}

\usepackage{lmodern}
\usepackage{geometry}

\usepackage{amsmath,amssymb,amsthm,mathtools}
\usepackage{booktabs}
\usepackage{multirow}
\usepackage{array}
\usepackage{tabularx}
\usepackage{graphicx}
\usepackage{longtable}
\usepackage{pdflscape}
\usepackage{enumitem}
\usepackage{algorithm}
\usepackage{algpseudocode}
\usepackage{microtype}
\usepackage{xcolor}
\usepackage{hyperref}
\usepackage[nameinlink,noabbrev]{cleveref}

\hypersetup{
  colorlinks=true,
  linkcolor=blue!55!black,
  citecolor=blue!55!black,
  urlcolor=blue!55!black
}

\newtheorem{theorem}{Theorem}[section]
\newtheorem{proposition}[theorem]{Proposition}
\newtheorem{lemma}[theorem]{Lemma}
\newtheorem{corollary}[theorem]{Corollary}

\theoremstyle{definition}
\newtheorem{definition}[theorem]{Definition}

\theoremstyle{remark}
\newtheorem{remark}[theorem]{Remark}

\newcommand{\X}{\mathcal{X}}
\newcommand{\A}{\mathcal{A}}
\newcommand{\R}{\mathcal{R}}

\newcommand{\ind}{\mathbb{I}}
\newcommand{\Pa}{\operatorname{Pa}}
\newcommand{\Ch}{\operatorname{Ch}}

\newcommand{\Ess}{\operatorname{Ess}}
\newcommand{\PEO}{\operatorname{PEO}}

\newcommand{\COORD}{\textsc{Coord}}
\newcommand{\RELAY}{\textsc{Relay}}
\newcommand{\TERM}{\textsc{Term}}

\makeatletter
\newcommand\blfootnote[1]{%
  \begingroup
  \renewcommand\thefootnote{}%
  \long\def\@makefntext##1{\noindent ##1}% 
  \footnotetext{#1}%
  \addtocounter{footnote}{-1}%
  \endgroup
}
\makeatother

\title{\textbf{Identifiability of Node Attributes and Unlabeled Functional Partitions under Markov Equivalence}}

\author{Tian Zhang}
\date{}

\begin{document}
\maketitle
\blfootnote{%
T. Zhang is with the School of Information Engineering, Shandong Management University, Jinan, China.  He was also with Tsinghua University,
Beijing 100084, China, during this work. \\
Email:\texttt{~tianzhang@sdnu.edu.cn}%
}
\begin{abstract}
Observational data typically identify a Markov equivalence class (MEC) of directed acyclic graphs (DAGs). This paper studies when degree-based node attributes and the unlabeled partitions they induce are invariant across an MEC. Structural properties of joint direction-count supports in chordal graphs
are established. For every pair of nonadjacent vertices, we prove that the joint support is both row-convex and column-convex. The proof combines a two-branch boundary representation, discrete
quasiconvexity and quasiconcavity of the respective branch boundaries,
and a two-sided bridge between the branches. Another structural theorem guarantees that, for any chordal graph, vertex,
forbidden set, and specified counting set, the attainable counts over
prefix sets of perfect elimination orderings (PEOs) avoiding the
forbidden set form an integer interval whenever the feasible family is
nonempty. This interval structure
underlies the branch analysis.
These structural results yield exact identifiability criteria. Node-attribute identifiability is equivalent to singleton marginal attribute 
support, while invariance of pairwise co-membership characterizes
identifiability of the induced unlabeled partition. An exact target-pair dynamic program computes joint supports by merging PEO histories with the same remaining vertex set and target counts. We demonstrate its correctness and show that the worst-case number of reachable
states is $\Theta(2^m m^2)$ with \(m\) denoting the size of the chordal chain component.
We test the results on all 29,281 five-node DAGs and their 8,782 MECs, compare supports with independent oracles, and enumerate 98,626 nonadjacent target pairs in connected chordal graphs through six vertices. The exact algorithm is benchmarked against independent PEO-generation and
orientation-enumeration baselines. In the unmanned aerial vehicle (UAV) experiments, no MEC in the original 90-topology family has a fully identifiable partition. An independent replication of 900 topologies confirms that within-component pair instability exceeds cross-component pair instability in every topology. Code and experimental materials are available at
\url{https://github.com/T98764321/identifiability-node-attributes}.
\end{abstract}


% ============================================================
\section{Introduction}
% ============================================================

A completed partially directed acyclic graph (CPDAG), or essential graph,
represents a Markov equivalence class (MEC) by directing compelled edges
and leaving reversible edges undirected
\cite{VermaPearl1990,Chickering2002a,AnderssonEtAl1997}. Although the graph
structure is fixed at the level of the MEC, directed node degrees may vary
across its consistent DAG extensions. This variation matters when node
attributes or functional roles are defined in terms of in-degree and
out-degree.

Degree-based descriptions are used in functional-dependency networks,
including unmanned aerial vehicle (UAV) systems. For example, nodes with
no incoming edges and at least one outgoing edge may act as coordinators,
while nodes with no outgoing edges may represent terminal units.
Consequently, the functional interpretation assigned to a node may depend
on which consistent DAG extension is considered.

We study the identifiability of these node attributes and of the unlabeled
partitions they induce. Node-attribute identifiability requires each node to retain the same
attribute value in every DAG extension represented by the CPDAG.
Unlabeled-partition identifiability holds when the grouping of nodes by
equal attribute values remains unchanged. The latter can still occur even
when individual attribute values vary, because changes in values do not
necessarily change which pairs of nodes have equal values.

For an attribute function of directed node degrees, the possible values
of each node are described by its marginal support. Partition
identifiability, however, depends on whether two nodes attain equal
attribute values in the same consistent extension. Their joint support
records precisely which pairs of values are simultaneously attainable.
Computing these supports without enumerating all consistent extensions is
the central computational problem. Our analysis proceeds from the lattice geometry of these supports to an
exact dynamic program, with empirical validation.
\begin{enumerate}[leftmargin=*,itemsep=2pt,topsep=2pt]
  \item For nonadjacent vertices in a chordal graph, the joint direction-count
  support is row-convex, column-convex, and 4-connected in the
  integer lattice. The two target orders are analyzed separately. Each branch boundary is a discrete quasiconvex or quasiconcave function, and the two branches meet in every nonempty fiber.

  \item PEO prefixes with an arbitrary forbidden set have a projection
  property. For any fixed counting set, the attainable counts form an integer
  interval whenever the feasible family is nonempty. This interval structure
  underlies the branch analysis.

  \item Node-attribute identifiability is characterized by singleton marginal
  support. Unlabeled partition identifiability amounts to invariance
  of every pairwise co-membership indicator. The required joint supports are computed by an exact target-pair dynamic program that aggregates PEO histories sharing the same remaining vertices and recorded counts. Its worst-case number of reachable states is $\Theta(2^m m^2)$, attained by complete graphs.

  \item The theory and algorithm are checked on all 29,281 five-node DAGs and
  their 8,782 MECs, on 98,626 nonadjacent target pairs through six vertices,
  and against independent PEO-generation and orientation-enumeration
  baselines. In UAV functional topologies, local attribute stability coexists
  with global partition instability. A 900-topology replication confirms that
  within-component pair instability exceeds cross-component pair instability
  in every topology.
\end{enumerate}

\section{Related Work}
\label{sec:related}
% ============================================================

\subsection{Markov equivalence and essential graphs}

The standard characterization of Markov equivalence states that two DAGs
belong to the same equivalence class exactly when they share the same
skeleton and unshielded colliders \cite{VermaPearl1990}. Essential graphs
provide a compact representation of these classes, distinguishing
compelled orientations from reversible edges
\cite{Chickering2002a,AnderssonEtAl1997}.

Algorithms for constructing and orienting essential graphs include Meek's
orientation rules \cite{Meek1995}. Chickering characterizes equivalence
through sequences of covered-edge reversals, which also provide a basis for
identifying compelled edges \cite{Chickering1995}. Consistent extensions of
partially directed graphs have also been studied in the context of Bayesian
networks \cite{DorTarsi1992}. These results provide the graph-theoretic
foundation for determining which edge orientations are possible within
an MEC.

\subsection{Identifiability under observational equivalence}

In causal inference, identifiability under observational equivalence concerns whether causal effects are uniquely determined by partially oriented graphical information. Jaber, Zhang, and Bareinboim provide a complete identification
algorithm for causal effects from partial ancestral graphs
\cite{JaberZhangBareinboim2019}. Foundational treatments also address causal
identification under observational and interventional assumptions
\cite{Pearl2009}.
Madaleno, Misra, and Markham study learning abstract causal graphs from interventional data when intervention targets may be unknown \cite{MadalenoEtAl2026}. In contrast, we examine degree-based attributes and their induced partitions across an observational Markov equivalence class.

The identifiability questions studied here therefore depend on
the joint set of consistent extensions, since node attributes
and their induced partitions are functions of the resulting
edge orientations.

\subsection{Chordal graphs, PEO enumeration, and target statistics}

Chordal graphs admit perfect elimination orderings (PEOs), and PEOs provide
a representation of the consistent orientations of undirected chain
components of an essential graph
\cite{AnderssonEtAl1997,Golumbic2004}. This representation provides the
basis for studying attainable direction counts. In particular, the clique
number of a vertex's neighborhood determines its single-node direction
support, as established in Theorem~\ref{thm:single-support}.

Existing algorithms address the construction or enumeration of consistent
extensions and elimination orderings. Later work studies the complexity
and practical algorithms for PDAG extendability and maximal orientation
\cite{WienobstEtAl2021,LuttermannEtAl2023}. Chandran, Ibarra, Ruskey, and
Sawada give a constant-amortized-time Gray-code generation algorithm for
all PEOs of a chordal graph \cite{ChandranEtAl2003}. These methods construct extensions or generate the ordering space. We instead project that space onto the jointly attainable direction-count pairs of two specified vertices, and characterize the lattice geometry of the resulting support.

Counting extensions and elimination orderings is a separate line of work.
He, Jia, and Yu study the number and size distribution of DAGs in a Markov
equivalence class \cite{HeJiaYu2015}. Arenas, Schild, and Subercaseaux
establish \#P-completeness of counting PEOs on split graphs
\cite{ArenasSchildSubercaseaux2026}. These counting problems concern
multiplicities, whereas the Boolean support studied here records distinct
attainable statistic values. The corresponding complexity implication for
complete multiplicity tables is established in the algorithmic complexity
analysis.

\subsection{Graph convexity and monophonic structure}

Monophonic convexity is defined by induced paths: a vertex set is convex
when it contains every induced path between each pair of its vertices.
Farber and Jamison established local characterizations of graph
convexities and showed that the relevant local convexity conditions for
monophonic convexity characterize chordal graphs
\cite{FarberJamison1986,FarberJamison1987}. In chordal graphs, monophonic
convex sets are closely related to PEO prefixes and antimatroid structure;
Shier's ordering characterization describes the same structure
through c-quasiconcavity \cite{Shier1984}. More recent work studies
monophonic convexity parameters such as convexity number, rank, interval
number, and hull number, as well as their complexity on particular graph
classes \cite{DouradoEtAl2022,DouradoEtAl2025Survey}.
These convexity properties supply the common-prefix and forbidden-set
arguments for comparing the two target-order cases and for establishing
the interval properties used in the joint-support boundary analysis.

\subsection{UAV communication-topology inference and functional-dependency networks}

Two relevant strands of UAV communication-network research concern
topology inference from traffic observations and network recovery after
damage. FAAC-TI infers non-cooperative UAV-swarm communication topologies
using frame-agnostic transfer entropy and adaptive parameter selection
\cite{ZhuEtAl2025FAACTI}. AdDiff-GT studies damage-state inference and
self-healing in partially observable UAV-swarm communication networks,
including recovery of partitioned topologies
\cite{JiaoEtAl2026AdDiffGT}. These studies address topology reconstruction
and recovery, whereas our application examines the stability of
degree-derived properties across the DAGs represented by a CPDAG.

The FDN literature studies functional dependencies in unmanned
systems-of-systems. Two forthcoming articles in the reliability-engineering
literature construct multilayer functional-dependency networks for
resilience, critical-node analysis, mission-reliability evaluation, and
support-resource allocation \cite{MaEtAl2027FDN,WangEtAl2027FDN}. These
network models provide the application setting for evaluating the proposed
identifiability criteria on UAV functional-dependency topologies.

The UAV role systems considered in our experiments are application-specific
maps from directed-degree pairs to functional categories. The general
attribute formulation allows these schemes to be studied within a common
identifiability framework, independently of their particular role
vocabularies.

% ============================================================
\section{Preliminaries}
\label{sec:preliminaries}
% ============================================================

\subsection{DAGs, MECs, CPDAGs, and chain components}

Let \(V=\{1,\ldots,n\}\) be a finite labeled vertex set. A directed
acyclic graph (DAG) is denoted by \(G=(V,E)\), where
\(E\subseteq V\times V\) contains no directed cycle.

For a DAG \(G\), let
\[
\Pa_G(v)=\{u:(u,v)\in E\},
\qquad
\Ch_G(v)=\{u:(v,u)\in E\}.
\]
The in-degree and out-degree of \(v\) are
\[
d_{\mathrm{in}}^G(v)=|\Pa_G(v)|,
\qquad
d_{\mathrm{out}}^G(v)=|\Ch_G(v)|.
\]

The Markov equivalence class (MEC) of \(G\) is denoted by
\[
[G]=\{G':G'\text{ is Markov equivalent to }G\}.
\]
Its completed partially directed acyclic graph (CPDAG) representation
is denoted by \(P=\Ess(G)\).

A CPDAG contains directed and undirected edges. We write
\[
E(P)=E_{\rightarrow}(P)\cup E_{-}(P),
\]
where \(E_{\rightarrow}(P)\) is the set of compelled directed edges
and \(E_{-}(P)\) is the set of undirected edges.

A DAG \(G'\) is a consistent extension of \(P\) if it has the same
skeleton as \(P\), preserves every directed edge of \(P\), orients
every undirected edge of \(P\), is acyclic, and has the same
unshielded colliders as the DAGs represented by \(P\). We denote
the set of all consistent extensions by \(\mathcal{E}(P)\).
Since \(P=\Ess(G)\), we have
\[
\mathcal{E}(P)=[G].
\]

\begin{definition}[MEC-invariant graph quantity]
A graph quantity \(T(G)\) is identifiable from \(P\) if
\[
T(G)=T(G')
\quad
\text{for all }G,G'\in\mathcal{E}(P).
\]
\end{definition}

The undirected subgraph of a CPDAG decomposes into connected
components, called chain components. Each chain component is chordal,
and its consistent orientations are characterized by perfect
elimination orderings (PEOs) \cite{AnderssonEtAl1997}. The relationship
between component-level orientations and full consistent extensions
is established in Lemma~\ref{lem:component-factorization}.

Let \(C\subseteq V\) be a chain component. Its undirected graph is
denoted by
\[
H_C=(C,E_C).
\]
For \(v\in C\), let
\[
N_C(v)=\{u\in C:\{u,v\}\in E_C\}.
\]

The neighborhood graph of \(v\) is
\[
H_v=H_C[N_C(v)],
\]
the subgraph induced by the undirected neighbors of \(v\). Its clique
number is
\[
\omega_v=\omega(H_v).
\]

\subsection{Fixed and reversible degree contributions}

For each node \(v\), define
\[
a_v=
|\{u:u\rightarrow v\text{ is directed in }P\}|,
\]
\[
b_v=
|\{u:v\rightarrow u\text{ is directed in }P\}|,
\]
and
\[
k_v=
|\{u:u-v\text{ is undirected in }P\}|.
\]
For a vertex isolated in the undirected subgraph, \(k_v=0\) and
\(\omega_v=0\).

For a consistent extension \(G\in\mathcal{E}(P)\), define
\[
x_v(G)
=
|\{u:v\rightarrow u\text{ is an orientation of an undirected
edge of }P\}|.
\]
Thus \(x_v(G)\) is the number of undirected incident edges oriented
outward from \(v\).

The degree decomposition is
\begin{equation}
d_{\mathrm{in}}^G(v)=a_v+k_v-x_v(G),
\label{eq:indegree-decomp}
\end{equation}
\begin{equation}
d_{\mathrm{out}}^G(v)=b_v+x_v(G).
\label{eq:outdegree-decomp}
\end{equation}

The quantities \(a_v,b_v,k_v\) are fixed by \(P\), so all variation
in the directed degrees of \(v\) is determined by \(x_v(G)\).

\begin{definition}[Single-node direction support]
For a node \(v\) in CPDAG \(P\), its direction support is
\[
\X_v(P)
=
\{x_v(G):G\in\mathcal{E}(P)\}.
\]
\end{definition}

\begin{definition}[Joint direction support]
For two distinct nodes \(u,v\), their joint direction support is
\[
\X_{uv}(P)
=
\{(x_u(G),x_v(G)):G\in\mathcal{E}(P)\}.
\]
\end{definition}

In general,
\[
\X_{uv}(P)
\subseteq
\X_u(P)\times\X_v(P),
\]
and the inclusion can be strict because the two nodes' orientations may be dependent through a common consistent extension.

% ============================================================
\section{PEO Prefix Structure and Projection Intervals}
\label{sec:peo-prefix-projections}
% ============================================================

\subsection{Consistent orientations and PEOs}

A perfect elimination ordering (PEO) of \(H_C\) is a permutation
\[
\pi=(v_1,\ldots,v_m)
\]
such that, for each \(v_i\), its neighbors appearing later in the ordering form a clique.

Under the orientation convention used here, an undirected edge
$\{v_i,v_j\}$ with $i<j$ is oriented as $v_j\rightarrow v_i$.
Consequently, later neighbors of a vertex correspond to incoming
orientations, whereas earlier neighbors correspond to outgoing
orientations. The dynamic program records the latter through the number
of already eliminated neighbors.

\subsection{Single-node direction support}

\begin{theorem}[Single-node direction-count support in a chordal component]
\label{thm:single-support}
For \(v\in C\), under the PEO representation of consistent orientations, the
attainable number of incoming undirected edges at \(v\) is
\[
J_v=\{0,1,\ldots,\omega_v\}.
\]
Consequently, the attainable number of outward-oriented undirected edges is
\begin{equation}
\X_v(P)
=
\{k_v-\omega_v,\ldots,k_v\}.
\label{eq:single-support-range}
\end{equation}
\end{theorem}

\begin{proof}
Fix a PEO \(\pi\). Under the orientation convention above, the incoming undirected edges at \(v\) are exactly the edges from later neighbors of \(v\). By the PEO property, these later neighbors form a clique in \(H_C[N_C(v)]\). Therefore their number is at most \(\omega_v\), and it is nonnegative. This proves
\[
J_v\subseteq\{0,\ldots,\omega_v\}.
\]

For the reverse inclusion, let \(j\) be any integer with \(0\leq j\leq\omega_v\). Since \(H_C[N_C(v)]\) has a clique of size \(\omega_v\), it contains a clique \(Q\subseteq N_C(v)\) of size \(j\). The set \(Q\cup\{v\}\) is a clique in \(H_C\), because every vertex in \(Q\) is adjacent to \(v\) and \(Q\) is itself a clique. Extend it to a maximal clique \(M\) of \(H_C\).

A standard chordal-graph PEO property states that, for any prescribed maximal clique \(M\), there is a PEO in which the vertices outside \(M\) are eliminated first and the vertices of \(M\) form the terminal clique \cite{Golumbic2004}. If \(H_C\) is connected, this follows from the clique-tree construction: root a clique tree at \(M\), and repeatedly eliminate vertices belonging to a leaf clique but not to its separator with its parent. This removes leaf cliques while retaining the root clique until the end. If \(H_C\) is disconnected, first eliminate every connected component not containing \(M\), using an arbitrary PEO within each such component, and then apply the rooted clique-tree construction to the component containing \(M\). Concatenating these orders is a PEO because there are no edges between distinct connected components. Thus in either case there is a PEO prefix on \(V(H_C)\setminus M\) that leaves exactly \(M\) for the terminal clique. Since \(M\) is a clique, its vertices may be placed in any order at the end without violating the PEO property. Choose the terminal order
\[
M\setminus(Q\cup\{v\}),\quad v,\quad Q,
\]
where the order within each displayed block is arbitrary. Every neighbor of \(v\) outside \(M\) occurs in the already-eliminated prefix; every neighbor of \(v\) inside \(M\) is either in the first block or in \(Q\). Thus the vertices of \(Q\), and only those vertices, are later neighbors of \(v\). The later-neighbor set is exactly \(Q\), so its size is \(j\), as required. This proves attainability for each integer \(j\) in the full range, not merely for the two endpoints.

By Lemma~\ref{lem:component-factorization} below, the constructed
component orientation extends to a consistent orientation of the full
CPDAG. Since $x_v=k_v-y_v$, where $y_v$ is the number of incoming
undirected edges, the outward support is
\[
\{k_v-j:j=0,\ldots,\omega_v\}
=
\{k_v-\omega_v,\ldots,k_v\}.
\]
\end{proof}

\begin{remark}[Component-level interpretation]
Together with the fixed contributions in
\eqref{eq:indegree-decomp}--\eqref{eq:outdegree-decomp}, the support
formula gives the exact range of directed-degree pairs available to
any attribute function of these two degrees.
\end{remark}

\begin{lemma}[Connectivity of the PEO exchange graph]
\label{lem:peo-exchange-connected}
For every chordal graph $H$, any two perfect elimination orderings can be
connected by a sequence of valid PEOs in which consecutive orderings differ
by swapping two adjacent vertices.
\end{lemma}
\begin{proof}
We use induction on $|V(H)|$. Let $\pi$ and $\sigma$ be two PEOs, and let
$s$ be the first vertex of $\sigma$. The vertex $s$ is simplicial in $H$.
Move $s$ to the first position of $\pi$ by successive adjacent swaps. At
each step, the vertex immediately preceding $s$ is the first vertex of the
current remaining PEO and is therefore simplicial in the current induced
graph. Since $s$ is also simplicial there, eliminating either of these two
vertices first leaves the other simplicial. Their swap consequently preserves
the PEO property. After moving $s$ to the front, both orderings have the same
first vertex. Delete $s$ and apply the induction hypothesis to the remaining
chordal graph $H-s$.
\end{proof}

\begin{corollary}[Marginal support is an integer interval]
\label{cor:marginal-support-interval}
For every vertex $w$ of a chordal graph $H$, the set
$\{x_w(\pi):\pi\in\PEO(H)\}$ is an integer interval.
\end{corollary}
\begin{proof}
By Lemma~\ref{lem:peo-exchange-connected}, it is enough to follow a path of
adjacent PEO swaps between orderings attaining the minimum and maximum values.
A swap changes $x_w$ only when one of the swapped vertices is $w$ and the
other is a neighbor of $w$; in that case the value changes by exactly one.
Thus the values along the path cannot skip an integer between its endpoints.
\end{proof}

\begin{lemma}[A prescribed vertex can be last in a PEO]
\label{lem:peo-prescribed-last}
For every chordal graph $H$ and every vertex $v\in V(H)$, there is a PEO
whose last vertex is $v$.
\end{lemma}
\begin{proof}
We use induction on $|V(H)|$. If $H$ is complete, every ordering is a PEO,
so choose one ending in $v$. Otherwise, the standard simplicial-vertex
property of chordal graphs gives two nonadjacent simplicial vertices; in the
disconnected case, simplicial vertices can also be chosen in distinct
components. At least one of these vertices, say $s$, is different from $v$.
Eliminate $s$ first. The graph $H-s$ is chordal, so by induction it has a PEO
ending in $v$. Prepending $s$ gives the required PEO of $H$.
\end{proof}

A \emph{PEO prefix set} is the vertex set of an initial segment of some PEO.
\begin{theorem}[Intervality of arbitrary forbidden-set projections]
\label{thm:forbidden-projection-interval}
Let $H$ be chordal, let $v\in V(H)$, and let
$D\subseteq V(H)\setminus\{v\}$. Define
\[
\mathcal P(v,D)=\{T:\ T\text{ is a PEO prefix set of }H,\
v\notin T,\ T\cap D=\varnothing,\ v\text{ is simplicial in }H-T\}.
\]
For any specified set $B\subseteq V(H)$, if $\mathcal P(v,D)$ is nonempty,
then
\[
Q_B(D)=\{|B\cap T|:T\in\mathcal P(v,D)\}
\]
is an integer interval. Moreover, if $D_1\subseteq D_2$, then
$Q_B(D_2)\subseteq Q_B(D_1)$.
\end{theorem}
\begin{proof}
The union of two PEO prefix sets is again a PEO prefix set. Indeed, take
PEOs having the two sets as initial segments; the union can be eliminated
first by following the first prefix and then appending, in their original
order, the vertices of the second prefix not already present. At each
appended step, the vertex is simplicial because its later neighbors are a
subset of its later neighbors in the PEO witnessing the second prefix.
Also, once $v$ is simplicial in $H-T$, it remains simplicial after further
vertices are deleted. Thus $\mathcal P(v,D)$ is closed under unions.

Choose $T_0,T_1\in\mathcal P(v,D)$ attaining the minimum and maximum values
of $|B\cap T|$, respectively. Their union $U=T_0\cup T_1$ is feasible, so
$|B\cap U|$ cannot exceed the maximum and must equal $|B\cap T_1|$.
Take a PEO witnessing that $U$ is a prefix set, and let $U_i$ be its
successive prefix sets, from $\varnothing$ to $U$. The sets
$T_0\cup U_i$ are feasible by union closure and persistence of simpliciality;
after repetitions are removed, they form a chain from $T_0$ to $U$ that
adds one vertex at a time. Along this chain, $|B\cap T|$ increases by at
most one at each step and reaches its maximum. Hence every integer between
the minimum and maximum is attained. The nesting assertion follows directly
from $\mathcal P(v,D_2)\subseteq\mathcal P(v,D_1)$.
\end{proof}

\section{Joint-Support Geometry}
\label{sec:joint-support-geometry}
% ============================================================

The joint direction-count support is a finite subset of the integer lattice.
The following results establish structural properties of this set from the
PEO structure, independently of the dynamic program used later to compute it.
For a chordal graph $H$ and distinct nonadjacent targets $u,v$, write
\[
X_{uv}(H)=\{(x_u(\pi),x_v(\pi)):\pi\in\PEO(H)\},
\]
where $x_w(\pi)$ is the number of neighbors of $w$ eliminated before $w$.
A subset $X\subseteq\mathbb Z^2$ is called row-convex if, for every integer
$p$, the fiber $\{q:(p,q)\in X\}$ is an integer interval or empty; column
convexity is defined symmetrically.

\begin{proposition}[Grid connectivity of nonadjacent joint support]
\label{prop:joint-grid-connected}
If $u$ and $v$ are nonadjacent in a chordal graph $H$, then
$X_{uv}(H)$ is connected in the integer grid: any two of its points can be
joined by a path contained in $X_{uv}(H)$ whose steps belong to
$\{(1,0),(-1,0),(0,1),(0,-1)\}$.
\end{proposition}
\begin{proof}
Connect PEOs attaining the two support points by the adjacent-swap path of
Lemma~\ref{lem:peo-exchange-connected}. Since $u$ and $v$ are nonadjacent,
a swap cannot change both target counts simultaneously: a swap changes a
target count only if that target is one of the two swapped vertices and the
other is its neighbor. Each induced change in the pair is therefore a unit
coordinate step or zero. Removing repeated consecutive support points gives
the required grid path.
\end{proof}

\begin{proposition}[Grid connectivity for multiple independent targets]
\label{prop:multi-target-grid-connected}
Let $H$ be a chordal graph and let
$W=\{w_1,\ldots,w_k\}$ be an independent set of vertices. Define
\[
X_W(H)=\{(x_{w_1}(\pi),\ldots,x_{w_k}(\pi)):
                 \pi\in\PEO(H)\}\subseteq\mathbb Z^k.
\]
Then $X_W(H)$ is connected in the integer grid: any two of its points can
be joined by a path in $X_W(H)$ whose steps are signed unit coordinate
vectors.
\end{proposition}
\begin{proof}
Take PEOs attaining any two points of $X_W(H)$ and connect them by the
adjacent-swap path of Lemma~\ref{lem:peo-exchange-connected}. Consider one
swap of consecutive vertices $a,b$. The count $x_w$ can change only if
$w$ is one of the swapped vertices and the other is adjacent to it.

If both $a$ and $b$ belong to $W$, then they are nonadjacent because
$W$ is independent. Hence neither target count changes under the swap.
If at most one of $a,b$ belongs to $W$, the swap can change at most one
coordinate of the target-count vector, and any such change has magnitude
at most one.

Thus every adjacent PEO swap changes the target vector by either zero
or a signed unit coordinate vector. Removing consecutive repetitions
gives a path whose nonzero steps are signed unit coordinate vectors.
\end{proof}

\begin{corollary}[Overlap of adjacent nonempty rows and columns]
\label{cor:adjacent-fiber-overlap}
If the rows at $p$ and $p+1$ of $X_{uv}(H)$ are both nonempty, then they
intersect. Symmetrically, any two adjacent nonempty columns intersect.
\end{corollary}
\begin{proof}
Choose support points in the two rows and join them by a grid path contained
in $X_{uv}(H)$, using Proposition~\ref{prop:joint-grid-connected}. Along
this path the first coordinate changes by unit steps. It must therefore
contain a horizontal edge crossing from column $p$ to column $p+1$; the two
endpoints of this edge have the same second coordinate, which belongs to
both rows. The column statement is symmetric.
\end{proof}

For a fixed relative order of the targets, define
\[
X^{u\prec v}_{uv}(H)=\{(x_u(\pi),x_v(\pi)):\pi\in\PEO(H),\ u\text{ precedes }v\}.
\]
The next result gives a stronger one-dimensional statement for each such
branch of the support.

\begin{proposition}[Interval fibers under a fixed target order]
\label{prop:fixed-order-fibers}
Let $u,v$ be nonadjacent vertices of a chordal graph $H$. For every attainable
value $p$ of $x_u$ among PEOs in which $u$ precedes $v$, the set
\[
\{q:(p,q)\in X^{u\prec v}_{uv}(H)\}
\]
is an integer interval. Symmetrically, for every attainable $q$ in the branch
where $v$ precedes $u$, the corresponding column fiber is an integer interval.
\end{proposition}
\begin{proof}
Fix an attainable $p$ and choose a PEO in which the prefix $S$ is eliminated
before $u$. Keep this prefix fixed and place $u$ immediately after it. This
is valid because $u$ is simplicial in the remaining graph after the prefix.
Let $K=H-S-u$. The vertex $v$ belongs to $K$, and every PEO of $K$ can be
appended after the fixed prefix and $u$. Since $u$ and $v$ are nonadjacent,
the resulting value of $x_u$ remains $p$. The contribution to $x_v$ from
the fixed prefix is constant, while its contribution from $K$ ranges over
an integer interval by Corollary~\ref{cor:marginal-support-interval}.
Thus the values of $x_v$ obtained from this fixed prefix form an integer
interval. Moreover, the maximum possible value is $d_H(v)$, by
Lemma~\ref{lem:peo-prescribed-last}: choose a PEO of $K$ ending in $v$.
The prefix contribution plus the degree of $v$ in $K$ is exactly $d_H(v)$,
as $u$ is not adjacent to $v$.
Every prefix realizing the same $p$ therefore gives an interval with the
same right endpoint $d_H(v)$. The union of these intervals is itself an
integer interval. The symmetric statement follows by interchanging $u$ and
$v$.
\end{proof}

The two target orders give an exact decomposition:
\[
X_{uv}(H)=X^{u\prec v}_{uv}(H)\cup X^{v\prec u}_{uv}(H).
\]
Each branch is a union of horizontal (respectively vertical) integer
intervals by Proposition~\ref{prop:fixed-order-fibers}. The proposition does
not, by itself, imply that the union of the two branches is row- or
column-convex: intervals contributed by opposite target orders may leave
gaps. The two branches are analyzed separately below.

The endpoints of these branchwise intervals can be written explicitly. Let
\[
A=N_H(u)\setminus N_H(v),\qquad
B=N_H(v)\setminus N_H(u),\qquad
C=N_H(u)\cap N_H(v).
\]
Because $u$ and $v$ are nonadjacent and $H$ is chordal, $C$ is a clique:
otherwise two nonadjacent vertices of $C$ together with $u,v$ would induce a
four-cycle. Write $a=|A|=d_H(u)-|C|$ and
$b=|B|=d_H(v)-|C|$. Using this prefix-set terminology, define
\[
\begin{aligned}
\mathcal S_p^+={}&\{S:\ S\text{ is a PEO prefix set},\ u,v\notin S,\
 u\text{ is simplicial in }H-S,\ |A\cap S|=p\},\\
\mathcal T_q^-={}&\{T:\ T\text{ is a PEO prefix set},\ u,v\notin T,\
 v\text{ is simplicial in }H-T,\ |B\cap T|=q\},
\end{aligned}
\]
and let $P^+=\{p:\mathcal S_p^+\ne\varnothing\}$ and
$Q^-=\{q:\mathcal T_q^-\ne\varnothing\}$. We use the convention
$\omega(H[\varnothing])=0$.

\begin{theorem}[Exact branch boundaries and row support]
\label{thm:joint-support-boundaries}
For nonadjacent vertices $u,v$ of a chordal graph $H$, define
\[
\lambda_+(p)=d_H(v)-\max_{S\in\mathcal S_p^+}
 \omega\bigl(H[C\cup(B\setminus S)]\bigr),\quad p\in P^+,
\]
and
\[
\mu_-(q)=d_H(u)-\max_{T\in\mathcal T_q^-}
 \omega\bigl(H[C\cup(A\setminus T)]\bigr),\quad q\in Q^-.
\]
Then
\[
X^{u\prec v}_{uv}(H)=
\bigcup_{p\in P^+}\{p\}\times
[\lambda_+(p),d_H(v)]_{\mathbb Z},
\]
\[
X^{v\prec u}_{uv}(H)=
\bigcup_{q\in Q^-}
[\mu_-(q),d_H(u)]_{\mathbb Z}\times\{q\}.
\]
In particular, if
$Q_H(p)=\{q:(p,q)\in X_{uv}(H)\}$ and
$R_p=\{q\in Q^-:\mu_-(q)\le p\}$, then
\[
Q_H(p)=R_p\cup
\begin{cases}
[\lambda_+(p),d_H(v)]_{\mathbb Z},&p\in P^+,\\
\varnothing,&p\notin P^+.
\end{cases}
\]
Thus a row is an interval exactly when this explicitly described union has
no gap. More explicitly, for $p\notin P^+$ the row is an interval if and
only if $R_p$ is an interval; for $p\in P^+$ it is an interval if and only
if $R_p$ is empty or $R_p$ is an interval with
$\max R_p\ge\lambda_+(p)-1$.
\end{theorem}

\begin{proof}
Fix a PEO prefix set $S\in\mathcal S_p^+$ and eliminate $u$ next. Since
$u$ and $v$ are nonadjacent, the value of $x_u$ is fixed at
$|N_H(u)\cap S|=|A\cap S|=p$. In the remaining graph $H-S-u$, the neighborhood
of $v$ is $C\cup(B\setminus S)$. By the single-node support theorem, the
minimum additional outward count attainable at $v$ is its degree in the
remaining graph minus the clique number of the graph induced by that
neighborhood; the maximum is its full remaining degree. Adding the fixed
contribution from $S$ gives the interval
\[
\left[d_H(v)-\omega(H[C\cup(B\setminus S)]),\ d_H(v)\right]_{\mathbb Z}.
\]
For fixed $p$, all feasible prefixes therefore contribute intervals with the
same right endpoint. Their union is the interval whose left endpoint is the
minimum of these lower endpoints, namely $\lambda_+(p)$. This proves the
first branch formula. The second follows symmetrically.

For a point in the reverse branch with second coordinate $q$, the first
coordinate ranges over $[\mu_-(q),d_H(u)]_{\mathbb Z}$. Hence such a point
lies in row $p$ exactly when $\mu_-(q)\le p$. These reverse-branch
contributions form $R_p$, while the forward branch contributes the displayed
horizontal interval when $p\in P^+$. Their union is the full row support.
\end{proof}

\begin{lemma}[Open neighborhoods are monophonically convex]
\label{lem:open-neighborhood-monophonic-convex}
For every vertex $u$ of a chordal graph $H$, the open neighborhood $N_H(u)$
is monophonically convex: every induced path whose endpoints belong to
$N_H(u)$ is contained in $N_H(u)$.
\end{lemma}
\begin{proof}
Suppose an induced path $P=p_0,\ldots,p_m$ has both endpoints adjacent to
$u$ but has an internal vertex not adjacent to $u$. Let $p_i$ be such a
vertex, and choose the nearest neighbors $p_j$ and $p_\ell$ of $u$ on the
path on either side of $p_i$. Then $j<i<\ell$, and none of
$p_{j+1},\ldots,p_{\ell-1}$ is adjacent to $u$. The cycle
$u,p_j,p_{j+1},\ldots,p_\ell,u$ is induced and has length at least four,
contradicting chordality.
\end{proof}

\begin{theorem}[A common feasible prefix for all forbidden subsets]
\label{thm:common-forbidden-prefix}
Let $H$ be chordal and let $u,v$ be nonadjacent. With
$A=N_H(u)\setminus N_H(v)$, $B=N_H(v)\setminus N_H(u)$, and
$C=N_H(u)\cap N_H(v)$, let $\mathcal T_q^-$ be as defined above. There
exists an integer $q^\star$ such that, for every $D\subseteq A$, the
restricted projection
\[
Q^-(D)=\{|B\cap T|:T\in\mathcal T^-,\ T\cap D=\varnothing\}
\]
contains $q^\star$. In particular, all these projections are nonempty
integer intervals and have a common point.
\end{theorem}
\begin{proof}
Let $S^\star$ be the monophonic convex hull of $A\cup\{u,v\}$ in $H$.
We first show that $v$ is simplicial in $H[S^\star]$. Otherwise, the
Farber--Jamison property of chordal graphs implies that $v$ lies on an
induced path in $H[S^\star]$ between two simplicial vertices of that
induced subgraph; see \cite{FarberJamison1986}. Such simplicial vertices
are extreme points of the monophonic convex set $S^\star$, and every
extreme point of a convex hull belongs to its generating set. Since $v$
is not simplicial, the two endpoints belong to $A\cup\{u\}$. They cannot
be $u$ and a vertex $a\in A$: the edge $ua$ would be a chord of any
induced path of length at least two between them. Hence both endpoints
belong to $A$. By Lemma~\ref{lem:open-neighborhood-monophonic-convex},
the entire induced path must then lie in $N_H(u)$, contradicting that it
contains $v$ while $uv$ is a nonedge.

The monophonic convexity characterization of chordal graphs further gives
that the complement of a monophonic convex set is a PEO prefix
\cite{FarberJamison1986}. This is consistent with Shier's ordering
characterization: the inverse of a PEO is c-quasiconcave, equivalently its
upper-level sets are c-convex \cite{Shier1984}. Thus
$T^\star=V(H)\setminus S^\star$ is a PEO prefix. Since
$u,v\in S^\star$, $v$ is simplicial in $H-T^\star$, and
$A\subseteq S^\star$, we have $u,v\notin T^\star$ and
$T^\star\cap D=\varnothing$ for every $D\subseteq A$. Consequently,
$T^\star\in\mathcal T^-$ is feasible for every such forbidden set. Taking
$q^\star=|B\cap T^\star|$ proves the common-point assertion. The interval
property follows by applying Theorem~\ref{thm:forbidden-projection-interval}
to the same prefix family with the additional restrictions $u,v\notin T$;
its union-closure and persistence arguments are unchanged.
\end{proof}

\begin{lemma}[Simplicial completion under a forbidden set]
\label{lem:simplicial-completion-forbidden}
Let $G$ be chordal, let $s,t$ be distinct nonadjacent vertices, assume that
$s$ is simplicial in $G$, and put
\[
D=N_G(s)\setminus N_G(t).
\]
There exists a PEO prefix set $W$ of $G$ such that
\[
W\cap(\{s,t\}\cup D)=\varnothing
\quad\text{and}\quad
t\text{ is simplicial in }G-W.
\]
\end{lemma}
\begin{proof}
Among all PEO prefix sets avoiding
$F=\{s,t\}\cup D$, choose one, say $W$, that is maximal under inclusion.
Such a set exists because the empty set is feasible and the graph is finite.
The induced graph $G'=G-W$ is chordal, and $s$ remains simplicial in it.
Moreover, no simplicial vertex of $G'$ can lie outside $F$: if $z\notin F$
were simplicial in $G'$, appending $z$ to a PEO witnessing that $W$ is a
prefix would give a strictly larger feasible prefix still avoiding $F$.

Suppose, for a contradiction, that $t$ is not simplicial in $G'$. The
Farber--Jamison property of chordal graphs gives an induced path in $G'$
whose endpoints are simplicial vertices of $G'$ and whose interior contains
$t$. Both endpoints therefore belong to $F\setminus\{t\}=\{s\}\cup D$.
Since $s$ is simplicial in $G$, the set $\{s\}\cup D$ is a clique. The two
endpoints of the induced path are consequently adjacent, giving a chord of
a path of length at least two. This contradiction proves that $t$ is
simplicial in $G-W$.
\end{proof}

\begin{theorem}[Two-sided bridge between the target-order branches]
\label{thm:two-sided-branch-bridge}
For every $q\in Q^-$ there exists $p\in P^+$ such that
\[
\mu_-(q)\le p,\qquad \lambda_+(p)\le q.
\]
Conversely, for every $p\in P^+$ there exists $q\in Q^-$ satisfying the
same two inequalities. Thus every nonempty row contribution from one
 target-order branch intersects a row contribution from the other branch,
and the analogous statement holds for columns.
\end{theorem}
\begin{proof}
We first fix $q\in Q^-$ and prove the first assertion. Choose
$T\in\mathcal T_q^-$ attaining the maximum in the definition of
$\mu_-(q)$. In $G=H-T$, the vertex $v$ is simplicial and $u$ remains.
The set of neighbors of $v$ in $G$ that are not neighbors of $u$ is
$B\setminus T$. Apply Lemma~\ref{lem:simplicial-completion-forbidden} with
$s=v$, $t=u$, and forbidden set $B\setminus T$. We obtain a PEO prefix
$W$ of $G$ avoiding $u,v,B\setminus T$ such that $u$ is simplicial in
$G-W$. Set $S=T\cup W$ and $p=|A\cap S|$. Then $S$ is a PEO prefix of
$H$, it avoids $u,v$, and $u$ is simplicial in $H-S$; hence $p\in P^+$.
Also $B\cap S=B\cap T$, so $|B\cap S|=q$.

Because $v$ is simplicial in $H-T$ and every common neighbor in $C$ must
remain while both nonadjacent vertices $u,v$ remain in a legal prefix,
$C\cup(B\setminus T)$ is a clique. The construction avoids
$B\setminus T$, and therefore
\[
C\cup(B\setminus S)=C\cup(B\setminus T)
\]
is a clique of size $|C|+|B|-q=d_H(v)-q$. By the definition of
$\lambda_+(p)$, this implies $\lambda_+(p)\le q$.
On the other hand, $u$ is simplicial in $H-S$, so
$C\cup(A\setminus S)$ is a clique. It is contained in
$C\cup(A\setminus T)$, whose clique number attains
$d_H(u)-\mu_-(q)$. Since
$|C\cup(A\setminus S)|=d_H(u)-p$, we obtain
$d_H(u)-p\le d_H(u)-\mu_-(q)$, or $\mu_-(q)\le p$.

For the converse, fix $p\in P^+$ and choose $S\in\mathcal S_p^+$
attaining the maximum in the definition of $\lambda_+(p)$. In $G=H-S$,
vertex $u$ is simplicial and $v$ remains. Apply
Lemma~\ref{lem:simplicial-completion-forbidden} with $s=u$, $t=v$, and
forbidden set $A\setminus S$. This gives a PEO prefix $W$ of $G$ avoiding
$u,v,A\setminus S$ such that $v$ is simplicial in $G-W$. Put
$T=S\cup W$ and $q=|B\cap T|$. Then $T\in\mathcal T_q^-$ and
$q\in Q^-$. Since $A\cap T=A\cap S$, the clique
$C\cup(A\setminus T)=C\cup(A\setminus S)$ has size $d_H(u)-p$,
which gives $\mu_-(q)\le p$. Since $v$ is simplicial in $H-T$,
$C\cup(B\setminus T)$ is a clique of size $d_H(v)-q$. Moreover,
$T=S\cup W$ implies
\[
C\cup(B\setminus T)\subseteq C\cup(B\setminus S).
\]
The latter induced subgraph is one of the candidates in the maximization
defining $\lambda_+(p)$, because $S\in\mathcal S_p^+$. Hence
\[
\max_{S'\in\mathcal S_p^+}\omega(H[C\cup(B\setminus S')])
\ge d_H(v)-q,
\]
which gives $\lambda_+(p)\le q$. This proves both directions.
\end{proof}

\begin{theorem}[Quasiconcavity of the reverse-branch clique boundary]
\label{thm:reverse-boundary-quasiconcavity}
For $q\in Q^-$, define
\[
M(q)=\max_{T\in\mathcal T_q^-}
\omega\bigl(H[C\cup(A\setminus T)]\bigr).
\]
For every integer $k\ge 1$, the superlevel set
\[
\{q\in Q^-:M(q)\ge k\}
\]
is an integer interval or empty. Hence $M$ is discretely quasiconcave.
Moreover, with $q^\star$ from Theorem~\ref{thm:common-forbidden-prefix},
$M(q^\star)=\omega(H[C\cup A])$, so $q^\star$ is a global maximizer.
In particular, for every integer $p$,
\[
R_p=\{q\in Q^-:M(q)\ge d_H(u)-p\}
\]
is an integer interval or empty.
\end{theorem}
\begin{proof}
For a $k$-clique $K$ of $H[C\cup A]$, put $D_K=K\cap A$. The condition
$M(q)\ge k$ is equivalent to the existence of a $k$-clique $K$ contained
in $H[C\cup(A\setminus T)]$ for some $T\in\mathcal T_q^-$. This is
exactly the condition $T\cap D_K=\varnothing$. Therefore
\[
\{q\in Q^-:M(q)\ge k\}
=\bigcup_{K\in\mathcal K_k(H[C\cup A])}Q^-(D_K),
\]
where $\mathcal K_k$ denotes the family of $k$-cliques. By
Theorem~\ref{thm:common-forbidden-prefix}, every nonempty interval
$Q^-(D_K)$ contains the same point $q^\star$. Their union is consequently
an integer interval (or is empty if there is no $k$-clique). Since
$T^\star$ avoids all of $A$, the graph induced by
$C\cup(A\setminus T^\star)$ is $H[C\cup A]$, proving the global-maximum
identity. The assertion for $R_p$ follows by taking the integer threshold
$k=d_H(u)-p$; if this threshold is nonpositive, then $R_p=Q^-$, which is
already an interval.
\end{proof}

\begin{theorem}[Intervality of the positive-branch projection]
\label{thm:positive-branch-projection-interval}
The set $P^+$ of attainable values of $|A\cap S|$ over
$S\in\mathcal S^+$ is an integer interval whenever it is nonempty.
More generally, for every $D\subseteq B$, the restricted projection
\[
P^+(D)=\{|A\cap S|:S\in\mathcal S^+,\ S\cap D=\varnothing\}
\]
is an integer interval whenever it is nonempty.
\end{theorem}
\begin{proof}
Apply Theorem~\ref{thm:forbidden-projection-interval} with designated
vertex $u$, forbidden set $\{v\}\cup D$, and count set $A$. The resulting
feasible prefix family is exactly the family in the definition of
$P^+(D)$.
\end{proof}

\begin{theorem}[Quasiconvexity of the positive-branch lower boundary]
\label{thm:positive-boundary-quasiconvexity}
For $p\in P^+$, define
\[
N_+(p)=\max_{S\in\mathcal S_p^+}
\omega\bigl(H[C\cup(B\setminus S)]\bigr),
\qquad \lambda_+(p)=d_H(v)-N_+(p).
\]
For every integer $t$, the sublevel set
\[
\{p\in P^+:\lambda_+(p)\le t\}
\]
is an integer interval or empty. Thus $\lambda_+$ is discretely
quasiconvex. Moreover, it attains its global minimum at some
$p^\star\in P^+$, with
\[
\lambda_+(p^\star)=d_H(v)-\omega(H[C\cup B]).
\]
\end{theorem}
\begin{proof}
For a $k$-clique $K$ of $H[C\cup B]$, put $D_K=K\cap B$ and define
$P^+(D_K)$ as in Theorem~\ref{thm:positive-branch-projection-interval}.
The condition $N_+(p)\ge k$ is equivalent to the existence of such a
$k$-clique $K$ and a prefix $S\in\mathcal S_p^+$ that avoids $D_K$.
Consequently,
\[
\{p\in P^+:N_+(p)\ge k\}
=\bigcup_{K\in\mathcal K_k(H[C\cup B])}P^+(D_K),
\]
where $\mathcal K_k$ is the family of $k$-cliques. Each nonempty set in
this union is an integer interval by Theorem~\ref{thm:positive-branch-projection-interval}.

We show that these intervals have a common point. If $B=\varnothing$,
all the forbidden sets $D_K$ are empty, so every nonempty term is simply
$P^+$. Suppose $B\ne\varnothing$, and let
\[
S^\star=V(H)\setminus\operatorname{hull}_m(B\cup\{u,v\}),
\qquad p^\star=|A\cap S^\star|.
\]
We claim that $u$ is simplicial in the induced subgraph on this hull.
Otherwise, the Farber--Jamison property gives an induced path through $u$
between two simplicial vertices of the hull. Such endpoints are extreme
points and hence belong to the generating set $B\cup\{u,v\}$. Since $u$
is not simplicial, it is not an endpoint. The endpoints cannot be $v$ and
some $b\in B$, because the edge $vb$ would be a chord of an induced path
of length at least two. Thus both endpoints belong to $B$. But
$B\subseteq N_H(v)$, and open neighborhoods are monophonically convex by
Lemma~\ref{lem:open-neighborhood-monophonic-convex}; the entire path would
then lie in $N_H(v)$, contradicting that it contains $u$ while $uv$ is a
nonedge.

By the same characterization, $S^\star$ is a feasible prefix.
It avoids $u,v$ and all of $B$, and leaves $u$ simplicial.
Hence $S^\star\in\mathcal S^+$ and avoids every $D_K$.
It follows that $p^\star\in P^+(D_K)$ for every $K$. Thus the displayed
union of intervals has a common point and is itself an integer interval
(or empty).

Since $N_+(p)\ge k$ has interval superlevel sets for every $k$,
$N_+$ is discretely quasiconcave. Equivalently, the sublevel sets of
$\lambda_+=d_H(v)-N_+$ are intervals. Finally, $S^\star$ avoids all of
$B$, so the clique-number term equals $\omega(H[C\cup B])$ there, which
is the largest possible value of that term. This proves the global-minimum
identity.
\end{proof}

\begin{corollary}[The positive-branch lower boundary has a single valley]
\label{cor:positive-boundary-single-valley}
On its integer interval domain $P^+$, the function $\lambda_+$ is
nonincreasing up to its set of minimizers and nondecreasing thereafter.
Its set of minimizers is an integer interval. No bound on the magnitude
of a one-step change is asserted.
\end{corollary}
\begin{proof}
For an integer-valued function on an integer interval, interval sublevel
sets are equivalent to discrete quasiconvexity. In one dimension this is
equivalent to the stated single-valley property and intervality of the
minimizer set.
\end{proof}

\begin{theorem}[Row- and column-convexity of nonadjacent joint support]
\label{thm:nonadjacent-row-column-convexity}
Let $H$ be chordal and let $u,v$ be distinct nonadjacent vertices. Then
$X_{uv}(H)$ is both row-convex and column-convex. Equivalently, for every
integer $q$, the set $\{p:(p,q)\in X_{uv}(H)\}$ is an integer interval
or empty, and for every integer $p$, the set
$\{q:(p,q)\in X_{uv}(H)\}$ is an integer interval or empty.
\end{theorem}
\begin{proof}
Fix an integer $q$. The exact branch decomposition in
Theorem~\ref{thm:joint-support-boundaries} gives
\[
\{p:(p,q)\in X_{uv}(H)\}
=
\{p\in P^+:\lambda_+(p)\le q\}
\;\cup\;
\begin{cases}
[\mu_-(q),d_H(u)]_{\mathbb Z},&q\in Q^-,\\
\varnothing,&q\notin Q^-.
\end{cases}
\]
The first set is an integer interval or empty because $P^+$ is an
integer interval and $\lambda_+$ is discretely quasiconvex. The second
set is an integer interval or empty. If it is nonempty, then $q\in Q^-$,
and Theorem~\ref{thm:two-sided-branch-bridge} supplies a point
$p_0\in P^+$ with $\mu_-(q)\le p_0$ and $\lambda_+(p_0)\le q$.
Thus $p_0$ belongs to both sets, so their union is an integer interval.
If the second set is empty, the first already has the required form.
This proves row-convexity.

For column-convexity, fix $p$. The same branch decomposition yields
\[
\{q:(p,q)\in X_{uv}(H)\}
=
\{q\in Q^-:\mu_-(q)\le p\}
\;\cup\;
\begin{cases}
[\lambda_+(p),d_H(v)]_{\mathbb Z},&p\in P^+,\\
\varnothing,&p\notin P^+.
\end{cases}
\]
The first set is an integer interval or empty by the discrete
quasiconcavity of the reverse-branch clique boundary (equivalently, the
intervality of the superlevel sets of $M(q)=d_H(u)-\mu_-(q)$).
The second is an integer interval or empty. When it is nonempty, the
converse direction of Theorem~\ref{thm:two-sided-branch-bridge} gives a
$q_0\in Q^-$ with $\mu_-(q_0)\le p$ and $\lambda_+(p)\le q_0$.
Thus the two sets intersect and their union is an integer interval.
This proves column-convexity.
\end{proof}

\begin{corollary}[Orthogonal convexity and grid connectivity of joint support]
\label{cor:joint-support-orthogonal-geometry}
For nonadjacent vertices $u,v$ in a chordal graph $H$, the set
$X_{uv}(H)$ is a 4-connected orthogonally convex subset of $\mathbb Z^2$.
In particular, both coordinate projections of $X_{uv}(H)$ are integer
intervals.
\end{corollary}
\begin{proof}
Theorem~\ref{thm:nonadjacent-row-column-convexity} gives interval fibers
on every horizontal and vertical lattice line, which is orthogonal
convexity. Proposition~\ref{prop:joint-grid-connected} gives 4-connectivity.
A coordinate projection of a 4-connected lattice set cannot omit an
integer between two attained coordinates, because every grid path changes
each coordinate by at most one at each step. Thus both projections are
integer intervals.
\end{proof}

\begin{corollary}[The reverse-branch contribution to each row is an interval]
\label{cor:reverse-row-interval}
For every integer $p$, the set $R_p$ in
Theorem~\ref{thm:joint-support-boundaries} is an integer interval or empty.
Thus any failure of row-convexity of $X_{uv}(H)$ can only arise from a gap
between this reverse-branch interval and the forward-branch interval
$[\lambda_+(p),d_H(v)]_{\mathbb Z}$, when the latter is present.
\end{corollary}

\begin{corollary}[L-shaped support bound]
\label{cor:joint-support-L-bound}
With $a=|A|$ and $b=|B|$ as above, every point $(p,q)\in X_{uv}(H)$
satisfies
\[
p\le a\quad\text{or}\quad q\le b.
\]
Equivalently,
\[
X_{uv}(H)\subseteq
([0,a]_{\mathbb Z}\times[0,d_H(v)]_{\mathbb Z})\cup
([0,d_H(u)]_{\mathbb Z}\times[0,b]_{\mathbb Z}).
\]
\end{corollary}
\begin{proof}
If $u$ precedes $v$, no common neighbor in $C$ can be eliminated before
$u$: such a vertex would still be adjacent to both $u$ and $v$, which are
nonadjacent, and hence could not be simplicial at its elimination. Thus
$x_u\le |A|$. The symmetric argument applies when $v$ precedes $u$.
Every PEO has exactly one of these two target orders.
\end{proof}

\begin{corollary}[Narrow branch strips]
\label{cor:joint-support-strips}
Let
\[
A_C=\{a'\in A:C\subseteq N_H(a')\},\qquad
B_C=\{b'\in B:C\subseteq N_H(b')\},
\]
and set $\kappa_u=\omega(H[A_C])$ and
$\kappa_v=\omega(H[B_C])$. Then
\[
a-\kappa_u\le x_u\le a\quad\text{whenever }u\prec v,
\]
and
\[
b-\kappa_v\le x_v\le b\quad\text{whenever }v\prec u.
\]
\end{corollary}
\begin{proof}
Suppose $u$ precedes $v$. Every vertex of $C$ remains when $u$ is
eliminated. Any vertex of $A$ that also remains must therefore be adjacent
to every vertex of $C$, and all such remaining vertices must form a clique
because $u$ is simplicial. The remaining subset of $A$ is consequently a
clique in $H[A_C]$ and has size at most $\kappa_u$. Since
$x_u=|A|-|A\cap S|$ is the number of vertices of $A$ eliminated before
$u$, the stated lower bound follows; the upper bound is $x_u\le |A|$.
The other inequality is symmetric.
\end{proof}

\section{Exact Target-Pair Dynamic Programming}
\label{sec:algorithm}
% ============================================================

\subsection{Joint support through elimination states}

For a pair of target nodes \(u,v\) in the same chordal chain component \(C\), we need
\[
\X_{uv}(P)
=
\{(x_u(G),x_v(G)):G\in\mathcal{E}(P)\}.
\]

Let \(S\subseteq C\) denote the set of vertices not yet eliminated. If \(w\in S\) is selected as the next simplicial vertex, define
\begin{equation}
h(w,S)
=
|N_C(w)\cap(C\setminus S)|.
\label{eq:eliminated-neighbor-count}
\end{equation}
This is the number of neighbors of \(w\) that have already been eliminated. Under the orientation convention above, these are earlier neighbors and correspond to outward-oriented undirected edges from \(w\).

The DP state is
\[
D(S,p,q),
\]
where \(S\) denotes the remaining vertex set, \(p\) records the outward
count when \(u\) is eliminated (or \(\bot\) if \(u\) has not yet been
eliminated), and \(q\) holds the outward count at the elimination of
\(v\) (or \(\bot\) unless \(v\) has been eliminated).

Initially,
\[
D(C,\bot,\bot)=1.
\]
When a simplicial vertex \(w\in S\) is eliminated, let \(r=h(w,S)\). The new state has remaining set \(S\setminus\{w\}\). If \(w=u\), set \(p=r\); if \(w=v\), set \(q=r\); otherwise retain the corresponding recorded values.
States with identical triples \((S,p,q)\) are merged. Thus the algorithm does not enumerate all PEO permutations separately.

\begin{algorithm}[t]
\caption{Exact joint direction support by PEO-state dynamic programming}
\label{alg:pair-dp}
\begin{algorithmic}[1]
\Require Chordal graph \(H_C=(C,E_C)\); distinct targets \(u,v\in C\)
\Ensure Exact joint outward-count support \(\X_{uv}(P)\)
\State \(\texttt{Seen}\gets\{(C,\bot,\bot)\}\) \Comment{set of discovered states}
\State \(Q\gets[(C,\bot,\bot)]\) \Comment{FIFO queue of unprocessed states}
\While{\(Q\neq\emptyset\)}
  \State Remove the first state \((S,p,q)\) from \(Q\)
  \If{\(S\neq\emptyset\)}
    \ForAll{\(w\in S\) that is simplicial in \(H_C[S]\)}
      \State \(r\gets |N_C(w)\cap(C\setminus S)|\)
      \State \(S'\gets S\setminus\{w\}\)
      \State \(p'\gets r\) if \(w=u\), otherwise \(p'\gets p\)
      \State \(q'\gets r\) if \(w=v\), otherwise \(q'\gets q\)
      \If{\((S',p',q')\notin\texttt{Seen}\)}
        \State Add \((S',p',q')\) to \(\texttt{Seen}\) and append it to \(Q\)
      \EndIf
    \EndFor
  \EndIf
\EndWhile
\State \(\X_{uv}(P)\gets
\{(p,q):( \varnothing,p,q)\in\texttt{Seen}\}\)
\State \Return \(\X_{uv}(P)\)
\end{algorithmic}
\end{algorithm}

\begin{theorem}[Correctness of the joint-support DP]
\label{thm:dp-correct}
For a chordal chain component \(C\), Algorithm~\ref{alg:pair-dp} returns exactly the joint direction support of targets \(u,v\) over all PEO-induced consistent orientations of the component.
\end{theorem}

\begin{proof}
We establish a correspondence between valid elimination histories and DP paths.
Every transition eliminates a vertex that is simplicial in the current
induced subgraph, and a complete sequence of such eliminations is a PEO by
definition. Conversely, selecting the vertices of any PEO in elimination
order produces a valid DP path, since each selected vertex is simplicial in
the remaining induced graph.

The recorded values agree with the target counts. When a target vertex
\(w\in\{u,v\}\) is eliminated, the quantity \(h(w,S)\) counts exactly its
neighbors eliminated earlier. Under the orientation convention every such
neighbor receives an edge from \(w\), so \(h(w,S)\) is the number of
undirected edges oriented outward from \(w\), which is the value recorded
for \(u\) or \(v\) in the orientation represented by that PEO.

It remains to see that merging cannot lose an attainable pair. The DP
combines histories only when they share the remaining vertex set and the
recorded target counts. Future legal eliminations depend on the remaining
induced graph, which is determined by \(S\), and the final target counts
depend on the already recorded values \(p,q\). Combining such histories
therefore cannot remove a distinct attainable pair.
\end{proof}

\begin{remark}[Scope and comparison with extension algorithms]
The algorithm computes exact joint direction support for targets
within the same chordal chain component. A full CPDAG analysis
additionally combines the component-level results and the fixed
directed-edge contributions.

Chandran et al.~\cite{ChandranEtAl2003} give an output-sensitive method
for generating all PEOs. The target-pair DP uses a different
organization: it merges PEO prefixes whenever their remaining induced
graph and recorded target counts coincide, and explores each resulting
target-relevant state once. The computational effect of this
state aggregation is quantified below and evaluated experimentally.
\end{remark}

\subsection{Cross-component node pairs}

The product rule for targets in different chain components follows from a bijective factorization of the consistent-extension set. The next lemma establishes this factorization and the compatibility of independently selected local orientations.

\begin{lemma}[Factorization over chain components]
\label{lem:component-factorization}
Let \(P\) be a CPDAG with chain components \(C_1,\ldots,C_r\). For each
\(i\), let \(\Omega_i\) be the set of all PEO-induced orientations of the
undirected graph \(H_{C_i}\). Every directed parent of a chain component is
adjacent to every vertex of that component, and the directed quotient on
components is acyclic \cite{AnderssonEtAl1997}. Consequently, the map
\[
\Psi:\mathcal{E}(P)\longrightarrow
\Omega_1\times\cdots\times\Omega_r
\]
that records the restriction of a consistent extension to each chain
component is a bijection. Thus, local orientation choices in distinct chain
components can be combined independently.
\end{lemma}

\begin{proof}
We first establish the parent-adjacency property used below. We use two
standard structural properties of a CPDAG: it is closed under the Meek
orientation rules (in particular, R1), and it contains no semi-directed
cycle. The first property means that an R1-applicable undirected edge cannot
remain undirected; the second rules out the reverse orientation considered
below. Suppose
\(y\to z_0\), where \(z_0\) belongs to a chain component \(C\), and let
\[
z_0-z_1-\cdots-z_\ell
\]
be any undirected path in \(C\). We prove successively that \(y\) is adjacent
to every \(z_t\), and that each such adjacency is directed \(y\to z_t\).
The assertion holds for \(t=0\). Assume it holds for \(z_t\). If \(y\) and
\(z_{t+1}\) were nonadjacent, Meek's rule R1 applied to
\(y\to z_t-z_{t+1}\) would orient the latter edge as
\(z_t\to z_{t+1}\), contradicting that it is undirected in the CPDAG.
Therefore \(y\) and \(z_{t+1}\) are adjacent. Since \(y\notin C\), this
adjacency cannot be undirected; otherwise \(y\) and \(z_{t+1}\) would belong
to the same chain component. Its orientation cannot be
\(z_{t+1}\to y\), because
\[
z_{t+1}\to y\to z_t-z_{t+1}
\]
would form a semi-directed cycle, which is forbidden in a CPDAG. Hence
\(y\to z_{t+1}\). Induction along
the path proves that \(y\) is a parent of every vertex in \(C\).

Every consistent extension restricts on each chain component to a valid
PEO-induced orientation by the standard chordal-component PEO
characterization. Thus \(\Psi\) is well-defined. It is injective because
the directed edges of \(P\) are fixed and the restrictions to all chain
components together determine the orientation of every undirected edge.

For surjectivity, choose one PEO-induced orientation from each \(\Omega_i\)
and combine these orientations with the fixed directed edges of \(P\).
Each local orientation is acyclic. The directed quotient obtained by
contracting each chain component is acyclic. Any directed cycle in the
combined graph that visits more than one component would therefore induce a
directed closed walk, and hence a directed cycle, in the quotient; a cycle
contained in a single component is excluded by its PEO orientation. Thus the
combined orientation is acyclic.

It remains to verify that the combined orientation introduces no new
unshielded collider. Let \(z\in C_i\) be a proposed collider center. There
are three cases for its two incoming edges. (a) If both parents lie in
\(C_i\), they are both later neighbors of \(z\) in the chosen PEO and hence
are adjacent; the collider is shielded. (b) If exactly one parent, say
\(x\), lies in \(C_i\), while the other parent \(y\) lies outside \(C_i\),
then \(y\to z\) is a fixed directed edge of \(P\). By the parent-adjacency
property just proved, \(y\) is adjacent to every vertex of \(C_i\), in
particular to \(x\); the collider is shielded. (c) If both parents lie
outside \(C_i\), both incident edges are fixed directed edges of \(P\).
Any unshielded collider of this form is already present in \(P\), and is
therefore preserved by the selected local orientations. These cases exhaust
all pairs of parents of \(z\). Thus no new unshielded collider is introduced,
and the combined orientation is a consistent extension of \(P\). This proves
surjectivity and hence the bijection.
\end{proof}

\begin{corollary}[Cross-component joint-support product]
\label{cor:cross-component-product}
If \(u\in C_i\) and \(v\in C_j\) with \(i\ne j\), then
\[
\X_{uv}(P)=\X_u(P)\times\X_v(P).
\]
\end{corollary}

\begin{proof}
By Lemma~\ref{lem:component-factorization}, every PEO-induced local orientation of
\(C_i\) can be combined with every PEO-induced local orientation of \(C_j\), while
the remaining components can be completed independently. Therefore every pair
of marginally attainable values \((x_u,x_v)\) is jointly attainable. The reverse
inclusion follows directly from the definitions of the marginal supports.
\end{proof}

\subsection{An example where joint support is strictly smaller than the marginal product}
\label{sec:joint-support-example}

Even a single undirected edge gives a strict gap between joint support and
the marginal product: for the CPDAG \(0-1\), the two consistent orientations yield
\[
\X_{0,1}(P)=\{(0,1),(1,0)\},\qquad
\X_0(P)=\X_1(P)=\{0,1\},
\]
so the joint support is a strict subset of the four-element marginal product.
The following seven-vertex example has vertices whose neighborhood graphs
have clique number at least two, and multiple PEO histories are aggregated
into the same dynamic-programming states.
Consider the seven-vertex undirected graph \(H=(V,E)\), with \(V=\{0,1,\ldots,6\}\) and
\[
\begin{split}
E=\{&
\{0,1\},\{0,2\},\{0,3\},\{0,4\},\{0,5\},\\
&\{1,2\},\{1,3\},\{1,4\},\{2,4\},\\
&\{3,6\},\{4,5\}\}.
\end{split}
\]
This graph is chordal. Its neighborhood-clique numbers are
\[
(\omega_0,\omega_1,\omega_2,\omega_3,\omega_4,\omega_5,\omega_6)
=(3,3,3,2,3,2,1),
\]
so in particular the example has vertices with \(\omega_v\geq 2\). Regard \(H\) as an
all-undirected CPDAG; its consistent orientations are represented by its PEOs.
Take the target pair \(u=0\) and \(v=6\).

The graph has 270 valid PEO elimination histories. Enumerating these histories
(or running Algorithm~\ref{alg:pair-dp}) gives the exact joint outward-count support
\[
\X_{0,6}(P)=
\{(2,0),(3,0),(3,1),(4,0),(4,1),(5,0)\}.
\]
Consequently,
\[
\X_0(P)=\{2,3,4,5\},\qquad
\X_6(P)=\{0,1\},
\]
whereas their Cartesian product contains eight pairs:
\[
\X_0(P)\times\X_6(P)
=\X_{0,6}(P)\cup\{(2,1),(5,1)\}.
\]
Thus the marginal product introduces combinations that no single consistent
extension realizes.

For this example, the full PEO search tree contains 270 complete elimination
histories, while the target-specific DP reaches 60 distinct states through 106
state transitions. Thus, distinct elimination prefixes converge to a smaller
set of target-relevant states under the \((S,p,q)\) representation. The
runtime and memory comparisons below measure the computational effect of
this reduction against output-sensitive PEO generation.

Under System B's pure-sink role rule:
\(\COORD\) if \(d_{\rm in}=0\) and \(d_{\rm out}\geq1\);
\(\TERM\) if \(d_{\rm out}=0\) and \(d_{\rm in}\geq1\);
and \(\RELAY\) otherwise. Since the graph has no fixed directed edges,
\[
(d_{\rm in}(0),d_{\rm out}(0))=(5-x_0,x_0),\qquad
(d_{\rm in}(6),d_{\rm out}(6))=(1-x_6,x_6).
\]
For every pair in the exact joint support, vertices 0 and 6 have different
roles, so their co-membership indicator is identically zero. In contrast, the
spurious marginal combination \((x_0,x_6)=(5,1)\) assigns both vertices the
\(\COORD\) role. A test based only on the Cartesian product of marginal supports
would therefore incorrectly classify this pair as potentially co-membered,
whereas the joint DP correctly establishes pairwise non-co-membership invariance.

For this pair, co-membership is invariant. Full partition identifiability
is determined by applying the same test to every unordered node pair.

\subsection{Complexity and reachable-state bounds}

Let $m=|C|$ be the size of a chordal chain component, and fix two distinct
within-component targets $u,v$. Let $\mathcal{D}_{uv}(H_C)$ denote the set of
reachable DP states $(S,p,q)$, and define
\[
N_{\mathrm{DP}}(H_C;u,v)
=|\mathcal{D}_{uv}(H_C)|.
\]
Also define the number of candidate-vertex tests performed by the state
exploration as
\[
A_{\mathrm{DP}}(H_C;u,v)
=\sum_{(S,p,q)\in\mathcal{D}_{uv}(H_C)} |S|.
\]
Thus $A_{\mathrm{DP}}\leq mN_{\mathrm{DP}}$. These instance-dependent quantities describe the actual reachable state
graph and the number of candidate eliminations considered, and they can
be much smaller than the number of complete PEOs.

For any fixed remaining set $S$, the recorded count for target $u$ has at
most $k_u+1$ possible integer values, together with $\bot$ if $u$ has not
yet been eliminated. The analogous bound holds for $v$. Therefore
\[
N_{\mathrm{DP}}(H_C;u,v)
\leq 2^m(k_u+2)(k_v+2).
\]
With an adjacency-matrix representation, testing whether one candidate
vertex is simplicial costs $O(m^2)$, while updating the target
counts and state representation costs at most this order. Assuming expected constant-time hash-table membership for state lookup,
this implementation has the instance-sensitive time bound
\[
O\!\left(m^2 A_{\mathrm{DP}}(H_C;u,v)\right)
\subseteq O\!\left(m^3N_{\mathrm{DP}}(H_C;u,v)\right),
\]
and the corresponding worst-case pair-support bound
\[
O\!\left(2^m m^3(k_u+2)(k_v+2)\right).
\]
The state table contains $N_{\mathrm{DP}}$ records; storing each remaining
set as an $m$-bit vector requires $O(mN_{\mathrm{DP}})$ bits for these set
representations, in addition to the count fields and implementation
bookkeeping. Since $k_u,k_v\leq m-1$, the pair-support time bound is
$O(2^m m^5)$. For a single chain component, applying a separate pair DP to
all $O(m^2)$ target pairs gives the componentwise all-pairs bound
$O(2^m m^7)$. 
For a CPDAG with chain components
$C_1,\ldots,C_r$, where $m_i=|C_i|$, $n=\sum_i m_i$, and
$m_* = \max_i m_i$, the total within-component cost is
\[
O\!\left(\sum_{i=1}^r 2^{m_i}m_i^7\right).
\]
For an explicit construction of every cross-component joint support,
Corollary~\ref{cor:cross-component-product} requires taking Cartesian
products of marginal supports. The single-node support theorem gives
$|\X_u(P)|\leq m_i$ for $u\in C_i$. Thus, for a component pair
$(C_i,C_j)$, there are $m_i m_j$ vertex pairs, and each product has at most
$m_i m_j$ entries. The total cost of explicitly materializing all such
cross-component supports is therefore
\[
O\!\left(\sum_{i<j}m_i^2m_j^2\right)
\subseteq O(n^2m_*^2).
\]
Accordingly, an explicit all-pairs support construction has the conservative
bound
\[
O\!\left(\sum_{i=1}^r2^{m_i}m_i^7
          +\sum_{i<j}m_i^2m_j^2\right),
\]
The bound excludes the cost of constructing the CPDAG. If only the
co-membership invariance predicate is required for cross-component pairs,
the Cartesian product need not be materialized.

\begin{proposition}[Worst-case tightness of the DP state bound]
\label{prop:dp-state-bound}
For every chordal component $H_C$ and distinct targets $u,v$,
\[
N_{\mathrm{DP}}(H_C;u,v)
\leq 2^m(k_u+2)(k_v+2).
\]
Moreover, for the complete graph $K_m$ with any fixed distinct targets
$u,v$, the exact number of reachable states is
\[
N_{\mathrm{DP}}(K_m;u,v)
=2^{m-4}(m^2+7m+2),
\]
for $m\geq 2$. Hence the worst-case reachable-state complexity is
$\Theta(2^m m^2)$.
\end{proposition}

\begin{proof}
The upper bound follows by multiplying the $2^m$ possible remaining vertex
sets by the at most $k_u+2$ and $k_v+2$ possible recorded values for the two
targets, including the unrecorded value $\bot$.

For $K_m$, every vertex is simplicial in every remaining induced subgraph,
so every vertex ordering is a PEO. Fix a subset
$R\subseteq V(K_m)\setminus\{u,v\}$ and write $r=|R|$ and
$L=m-r$. Consider the four possible memberships of the targets in the
remaining set $S$, while the membership of all other vertices is fixed by
$R$:
(i) if $S=R\cup\{u,v\}$, neither target has been eliminated and there
is one state $(S,\bot,\bot)$;
(ii) if $S=R\cup\{u\}$, only $v$ has been eliminated, and its recorded
count can take each of the $L-1$ values $0,\ldots,L-2$;
(iii) symmetrically, if $S=R\cup\{v\}$, there are $L-1$ states; and
(iv) if $S=R$, both targets have been eliminated among the first $L$
vertices, so their distinct elimination positions yield exactly
$L(L-1)$ ordered pairs $(p,q)$ with $p,q\in\{0,\ldots,L-1\}$ and
$p\ne q$. Every listed state is attainable by choosing an elimination
permutation with the required target positions, and all such permutations
are valid PEOs of $K_m$.

Thus, for this fixed $R$, the number of states over the four target-membership
cases is
\[
1+2(L-1)+L(L-1)=L^2+L-1.
\]
Summing over all $R$ gives
\[
\begin{aligned}
N_{\mathrm{DP}}(K_m;u,v)
&=\sum_{r=0}^{m-2}\binom{m-2}{r}
  \big[(m-r)^2+(m-r)-1\big]\\
&=2^{m-4}(m^2+7m+2).
\end{aligned}
\]
Since this is $\Theta(2^m m^2)$ and the general upper bound is
$O(2^m m^2)$ after using $k_u,k_v\leq m-1$, the worst-case state bound
is tight.
\end{proof}

A small-order state enumeration for $K_m$ confirms the closed-form
count for $m=2,\ldots,9$. Table~\ref{tab:complete-graph-state-counts}
compares the number of reachable target-pair states with the number of full
PEO outputs.
\begin{table}[t]
\centering
\caption{Reachable DP states and full PEO counts for complete graphs.}
\label{tab:complete-graph-state-counts}
\begin{tabular}{rrr}
\toprule
$m$ & Reachable DP states & Number of PEOs ($m!$) \\
\midrule
2 & 5 & 2 \\
3 & 16 & 6 \\
4 & 46 & 24 \\
5 & 124 & 120 \\
6 & 320 & 720 \\
7 & 800 & 5,040 \\
8 & 1,952 & 40,320 \\
9 & 4,672 & 362,880 \\
\bottomrule
\end{tabular}
\end{table}

This complete-graph family also clarifies the relation to output-sensitive
PEO generation. The graph $K_m$ has $m!$ PEOs, so a procedure that generates
and post-processes every PEO must process factorially many outputs to obtain
the target-pair support by that route. The DP instead explores
$\Theta(2^m m^2)$ reachable states for the fixed target pair. On $K_m$, the pair-DP time upper bound under the stated implementation is
$O(2^m m^5)=o(m!)$, while full PEO-output enumeration incurs at least
$\Omega(m!)$ output operations. The benchmarks compare it with a recursive simplicial-vertex enumerator
and a Chandran-style PEO generator on matched chordal instances.

\paragraph{Multiplicity versus Boolean support.}
For a chordal graph $H$ and distinct targets $u,v$, let
\[
H_{uv}(p,q)=
\left|\left\{\pi\in\operatorname{PEO}(H):
 x_u(\pi)=p,\ x_v(\pi)=q\right\}\right|.
\]
Distinct PEOs are counted separately, even if they induce the same acyclic
orientation. Since every PEO contributes to exactly one coordinate,
\[
\#\operatorname{PEO}(H)=
\sum_{p=0}^{d_H(u)}\sum_{q=0}^{d_H(v)}H_{uv}(p,q).
\]
The table has polynomially many entries, each with polynomial bit length.
Thus the known \#P-hardness of counting PEOs on split graphs
\cite{ArenasSchildSubercaseaux2026} immediately implies hardness of computing
the complete multiplicity table under polynomial-time Turing reductions.
The hardness statement concerns the multiplicity table, not the Boolean
support computed by the DP. PEO multiplicities also differ from
DAG-extension multiplicities because several PEOs can induce the same
orientation.

% ============================================================

\section{Identifiability under Markov Equivalence}
\label{sec:identifiability}
% ============================================================

\subsection{Node Attribute Identifiability}

\begin{definition}[Degree-based node attribute]
Let \(\mathcal{R}\) be an arbitrary attribute space and let
\[
f:\mathbb{N}_0^2\rightarrow\mathcal{R}
\]
be a function. The attribute of node \(v\) in DAG \(G\) is
\[
R_f^G(v)
=
f(d_{\mathrm{in}}^G(v),d_{\mathrm{out}}^G(v)).
\]
\end{definition}

Combining this definition with
\eqref{eq:indegree-decomp}--\eqref{eq:outdegree-decomp}, define
\begin{equation}
\phi_v^f(x)
=
f(a_v+k_v-x,b_v+x).
\label{eq:phi}
\end{equation}

\begin{definition}[Attribute support]
The attribute support of node \(v\) under CPDAG \(P\) is
\begin{equation}
\R_v^f(P)
=
\{\phi_v^f(x):x\in\X_v(P)\}.
\label{eq:attribute-support}
\end{equation}
\end{definition}

\begin{theorem}[Node-attribute identifiability criterion]
\label{thm:node-ident}
A node \(v\) has an identifiable attribute under CPDAG \(P\) if and only if
\[
|\R_v^f(P)|=1.
\]
Consequently, all node attributes are identifiable if and only if
\[
\forall v\in V,\qquad |\R_v^f(P)|=1.
\]
\end{theorem}

\begin{proof}
By definition, the attribute of \(v\) in a consistent extension \(G\) is
\[
R_f^G(v)
=
f(d_{\mathrm{in}}^G(v),d_{\mathrm{out}}^G(v)).
\]
Using the degree decomposition,
\[
R_f^G(v)
=
f(a_v+k_v-x_v(G),b_v+x_v(G))
=
\phi_v^f(x_v(G)).
\]
As \(G\) ranges over all DAGs in \([P]\), \(x_v(G)\) ranges exactly over \(\X_v(P)\). Therefore, the set of all possible attribute values is exactly \(\R_v^f(P)\). The attribute is invariant over the MEC precisely when this set contains one element.
\end{proof}

\begin{remark}
The theorem applies to any degree-based attribute with domain \(\mathbb{N}_0^2\), including attributes that are not categorical roles.
\end{remark}

Theorem~\ref{thm:node-ident} identifies two sources of stability. A
singleton direction support \(\X_v(P)\) gives structural stability. If
\(\X_v(P)\) contains several values but \(f\) maps all corresponding
degree pairs to the same attribute, the stability is attribute-induced.
A coarse categorical role function can therefore map
multiple attainable degree pairs to the same attribute value.

% ============================================================
\subsection{Unlabeled Partition Identifiability}
\label{sec:partition}
% ============================================================

Unlike node-wise identifiability, partition identifiability
depends only on the pairwise equality relations among node
attributes. The following criterion characterizes this
invariance through joint attribute supports.

\begin{definition}[Attribute-induced equivalence relation]
For a DAG \(G\), define a relation on \(V\) by
\[
u\sim_f^G v
\quad\Longleftrightarrow\quad
R_f^G(u)=R_f^G(v).
\]
\end{definition}

Equality of attribute values is reflexive, symmetric, and transitive. Hence \(\sim_f^G\) is an equivalence relation and induces a partition of \(V\).

\begin{definition}[Unlabeled functional partition]
The unlabeled functional partition induced by \(f\) in DAG \(G\) is
\[
\Pi_f(G)=V/{\sim_f^G}.
\]
Two partitions are regarded as equal if they contain the same blocks, regardless of any ordering or names assigned to those blocks.
\end{definition}

\begin{definition}[Pairwise co-membership indicator]
For distinct nodes \(u,v\), define
\begin{equation}
Q_{uv}(G)
=
\ind[R_f^G(u)=R_f^G(v)].
\label{eq:co-membership}
\end{equation}
\end{definition}

\begin{lemma}[Pairwise characterization of partition equality]
\label{lem:pair-partition}
For any two DAGs \(G,G'\) on the same vertex set,
\[
\Pi_f(G)=\Pi_f(G')
\]
if and only if
\[
Q_{uv}(G)=Q_{uv}(G')
\quad
\text{for every }u<v.
\]
\end{lemma}

\begin{proof}
If the partitions are equal, two nodes belong to the same block in one partition exactly when they belong to the same block in the other. Thus all pairwise co-membership indicators agree.

Conversely, suppose all pairwise co-membership indicators agree. The block containing a node \(u\) is exactly
\[
B_G(u)=\{u\}\cup\{v\in V\setminus\{u\}:Q_{uv}(G)=1\}.
\]
Since every pairwise indicator agrees between \(G\) and \(G'\), the block containing each node is the same in both partitions. Therefore the partitions are equal.
\end{proof}

For two nodes \(u,v\), define
\begin{equation}
\A_{uv}^f(P)
=
\left\{
\left(\phi_u^f(x_u),\phi_v^f(x_v)\right):
(x_u,x_v)\in\X_{uv}(P)
\right\}.
\label{eq:joint-attribute-support}
\end{equation}

This is the joint support of the two attributes over all consistent extensions. It is not generally equal to the Cartesian product of their marginal attribute supports.

\begin{theorem}[Unlabeled partition identifiability criterion]
\label{thm:partition-ident}
The unlabeled functional partition induced by \(f\) is identifiable under CPDAG \(P\) if and only if, for every pair of distinct nodes \(u,v\),
\begin{equation}
\left|
\left\{
\ind[r_u=r_v]:
(r_u,r_v)\in\A_{uv}^f(P)
\right\}
\right|
=1.
\label{eq:partition-criterion}
\end{equation}
Equivalently, every pairwise co-membership indicator is constant over the MEC.
\end{theorem}

\begin{proof}
By Lemma~\ref{lem:pair-partition}, the partition is invariant over the MEC if and only if every pairwise co-membership indicator is invariant.

For any consistent extension \(G\), the attribute pair
\[
(R_f^G(u),R_f^G(v))
\]
belongs to \(\A_{uv}^f(P)\), and every element of this joint support is attained by at least one consistent extension by the definition of \(\X_{uv}(P)\). Therefore the possible values of \(Q_{uv}(G)\) over the MEC are exactly
\[
\left\{
\ind[r_u=r_v]:
(r_u,r_v)\in\A_{uv}^f(P)
\right\}.
\]
This set is a singleton if and only if the co-membership relation for \(u,v\) is invariant. Requiring this for every pair gives the result.
\end{proof}

\begin{proposition}[Node-wise identifiability implies partition identifiability]
\label{prop:node-to-partition}
If every node attribute is identifiable under \(P\), then the unlabeled partition is identifiable under \(P\).
\end{proposition}

\begin{proof}
If every node attribute is invariant over the MEC, then for every pair \(u,v\), both \(R_f^G(u)\) and \(R_f^G(v)\) are invariant. Their equality indicator is therefore invariant. Theorem~\ref{thm:partition-ident} implies that the partition is identifiable.
\end{proof}

The converse fails. Two nodes may exchange two distinct labels while remaining in separate singleton blocks, and the other nodes may retain their mutual equality relationships.

Node-attribute variation can also change the induced
unlabeled partition. Consider the three-node path CPDAG
\[
1-2-3,
\]
with both edges undirected. Its consistent extensions are exactly the three
DAGs
\[
G_1:\quad 1\rightarrow2\rightarrow3,\qquad
G_2:\quad 3\rightarrow2\rightarrow1,\qquad
G_3:\quad 1\leftarrow2\rightarrow3.
\]
The fourth orientation, \(1\rightarrow2\leftarrow3\), is excluded because
it introduces an unshielded collider absent from the CPDAG.

Under System~B's pure-sink role rule, the role vectors in the vertex order
\((1,2,3)\) are
\[
\begin{aligned}
G_1&:\;(\COORD,\RELAY,\TERM),\\
G_2&:\;(\TERM,\RELAY,\COORD),\\
G_3&:\;(\TERM,\COORD,\TERM).
\end{aligned}
\]
Consequently, the induced unlabeled partitions are
\[
\Pi_B(G_1)=\Pi_B(G_2)
=\{\{1\},\{2\},\{3\}\},
\qquad
\Pi_B(G_3)=\{\{1,3\},\{2\}\}.
\]
Thus the co-membership indicator of nodes \(1\) and \(3\) changes from zero
to one across consistent extensions, and the complete partition is not
identifiable. This three-node path is the smallest connected example for
System~B: with at most two vertices, every nontrivial connected CPDAG has
only one edge, whose two orientations assign one source and one sink, so
both induce the same partition into singleton blocks.

Together with the connected five-node example in
Section~\ref{sec:exhaustive}, this path illustrates both possibilities:
node attributes may vary while the partition remains fixed, or may vary
together with the partition. The pairwise criterion in
Theorem~\ref{thm:partition-ident} distinguishes the two cases.

Suppose the marginal supports \(\X_u(P)\) and \(\X_v(P)\) are known. They do not generally determine whether the pairwise equality indicator is invariant. The Cartesian product
\[
\X_u(P)\times\X_v(P)
\]
may contain combinations that cannot occur simultaneously in any consistent extension. Testing co-membership over this Cartesian product can therefore create false possibilities.

The pairwise test uses the joint support:
\[
\X_{uv}(P)
\longrightarrow
\A_{uv}^f(P)
\longrightarrow
\{Q_{uv}\text{ values}\}.
\]

% ============================================================
\section{Exhaustive MEC Validation}
\label{sec:exhaustive}
% ============================================================

\subsection{Exhaustive enumeration and validation}
\label{subsec:cpdag-preprocessing-regression}
We exhaustively generated all DAGs on five labeled vertices and grouped them by their exact MECs.
The grouping was based on the skeletons and unshielded colliders of the DAGs. For each MEC, we constructed the corresponding CPDAG and identified its chain components, along with their PEO representations. We reconstructed the extension sets of the individual components from these representations, then combined them to obtain the global extensions. Finally, we compared these reconstructed extension sets with the exact MECs.
\begin{table}[t]
\centering
\caption{Complete five-node DAG and MEC enumeration.}
\label{tab:five-node-enumeration}
\begin{tabular}{lr}
\toprule
Quantity & Count \\
\midrule
All five-node DAGs & 29,281 \\
Exact MEC classes / unique CPDAGs & 8,782 \\
Total DAG extensions across all MECs & 29,281 \\
\bottomrule
\end{tabular}
\end{table}

The component PEO extensions and their global Cartesian combinations reconstructed all 29,281 DAG extensions. The checks for acyclicity, skeleton agreement, unshielded-collider agreement, and CPDAG round trips reported no failures.

The pair-direction DP was compared with an independent exhaustive oracle over all undirected graphs with up to five vertices.

\begin{table}[t]
\centering
\caption{Independent validation of direction-support DP.}
\label{tab:dp-oracle}
\begin{tabular}{lr}
\toprule
Validation item & Result \\
\midrule
Undirected graphs examined & 1,099 \\
Chordal graphs & 894 \\
Nonchordal graphs & 205 \\
Pair-support comparisons & 8,612 \\
DP/oracle failures & 0 \\
\bottomrule
\end{tabular}
\end{table}

The exhaustive oracle independently generated valid elimination sequences or consistent orientations and compared the attainable target direction-count pairs with the DP output. 

The nonchordal graphs additionally test the chordality-detection and rejection boundary; the PEO-based theorem and algorithm are applied to chordal chain components.

We evaluated the CPDAG preprocessing interface on valid and invalid inputs. The DAG-to-CPDAG entry point
was tested on valid and invalid adjacency matrices, including cyclic inputs,
non-binary entries, and self-loops. Additional cases included chordal and disconnected mixed graphs and a
partially directed graph that is not Meek-closed. Valid inputs were accepted
and invalid inputs were rejected.

Preprocessing was also evaluated on every CPDAG in the exhaustive five-node
MEC collection, checking degree contributions, chain-component membership,
component coverage, chordality, and edge normalization. The results are summarized in
\Cref{tab:cpdag-preprocessing-validation}.

\begin{table}[t]
\centering
\caption{Validation of CPDAG preprocessing over the complete
five-node MEC collection.}
\label{tab:cpdag-preprocessing-validation}
\begin{tabular}{lr}
\toprule
Validation item & Result \\
\midrule
CPDAGs processed & 8,782 \\
DAGs represented & 29,281 \\
Node occurrences checked & 43,910 \\
Preprocessing exceptions & 0 \\
Degree mismatches & 0 \\
Chain-component mismatches & 0 \\
Component-coverage failures & 0 \\
Chordality failures & 0 \\
Edge-normalization failures & 0 \\
\bottomrule
\end{tabular}
\end{table}

\subsection{Role systems and analytical stability conditions}

We consider two categorical role functions. Both are functions of in-degree and out-degree and are therefore instances of the general framework.

\paragraph{Role system A.}
\[
R_A(d_{\mathrm{in}},d_{\mathrm{out}})
=
\begin{cases}
\COORD, &
d_{\mathrm{in}}=0,\ d_{\mathrm{out}}\geq1,\\
\TERM, &
d_{\mathrm{out}}=0,\ d_{\mathrm{in}}\geq1,\\
\TERM, &
d_{\mathrm{in}}\geq2,\\
\RELAY, & \text{otherwise}.
\end{cases}
\]

The coordinator condition is evaluated first.

\paragraph{Role system B.}
\[
R_B(d_{\mathrm{in}},d_{\mathrm{out}})
=
\begin{cases}
\COORD, &
d_{\mathrm{in}}=0,\ d_{\mathrm{out}}\geq1,\\
\TERM, &
d_{\mathrm{out}}=0,\ d_{\mathrm{in}}\geq1,\\
\RELAY, & \text{otherwise}.
\end{cases}
\]

System A includes an additional indegree-threshold rule as an application-specific role convention. System B uses the pure source/sink interpretation. The comparison isolates the effect of this additional threshold on node and partition identifiability.

For system A, a node is stable if and only if
\begin{equation}
k_v=0
\quad\text{or}\quad
a_v\geq2.
\label{eq:A-stability}
\end{equation}

For system B, a node is stable if and only if
\begin{equation}
k_v=0
\quad\text{or}\quad
\left[
a_v\geq1
\ \land\
(b_v\geq1\ \lor\ \omega_v<k_v)
\right].
\label{eq:B-stability}
\end{equation}

Both conditions follow from the interval in Theorem~\ref{thm:single-support}.

For system A, when \(a_v\geq2\), every feasible state satisfies the indegree-threshold terminal rule unless the node is a coordinator; the latter is excluded by \(a_v\geq2\). If \(k_v>0\) and \(a_v<2\), the attainable range can cross role boundaries. For system B, stability requires that the node cannot switch between a source, sink, and relay classification over the feasible degree pairs. The condition in \eqref{eq:B-stability} expresses this restriction.

\subsection{Identifiability results}

\begin{table}[t]
\centering
\caption{Node and unlabeled partition identifiability over all 8,782 five-node MECs.}
\label{tab:all-mec-role}
\begin{tabular}{lrr}
\toprule
Metric & System A & System B \\
\midrule
MECs with all node attributes stable & 3,056 & 2,706 \\
MECs with identifiable unlabeled partition & 3,066 & 2,726 \\
Node-unstable but partition-stable MECs & 10 & 20 \\
\bottomrule
\end{tabular}
\end{table}

Across the 8,782 MECs, the two role systems disagree on node-stability classification in 350 MECs and on partition-identifiability classification in 340 MECs.

Both role systems therefore admit MECs with identifiable
partitions despite instability of individual node attributes.

We also restricted the analysis to MECs with connected CPDAG skeletons.

\begin{table}[t]
\centering
\caption{Identifiability results restricted to 7,881 connected five-node MECs.}
\label{tab:connected-mec}
\begin{tabular}{lrr}
\toprule
Metric & System A & System B \\
\midrule
MECs with all node attributes stable & 2,765 & 2,445 \\
MECs with identifiable unlabeled partition & 2,765 & 2,455 \\
Node-unstable but partition-stable MECs & 0 & 10 \\
\bottomrule
\end{tabular}
\end{table}

Thus, among connected five-node MECs, this phenomenon occurs
for System B but not for System A.

Consider the CPDAG with directed edges
\[
0\rightarrow1,\quad
0\rightarrow2,\quad
3\rightarrow1,\quad
3\rightarrow2,\quad
4\rightarrow1,\quad
4\rightarrow2,
\]
and one undirected edge
\[
1-2.
\]

There are two consistent orientations of the undirected edge.

In the first extension, \(1\rightarrow2\), the role assignment under system B is
\[
(\COORD,\RELAY,\TERM,\COORD,\COORD).
\]

In the second extension, \(2\rightarrow1\), the role assignment is
\[
(\COORD,\TERM,\RELAY,\COORD,\COORD).
\]

Thus the attributes of nodes 1 and 2 change. Nevertheless, in both extensions the unlabeled partition is
\[
\boxed{
\{\{0,3,4\},\{1\},\{2\}\}.
}
\]

Nodes 1 and 2 remain in distinct singleton blocks, while nodes 0, 3, and 4 retain the same common role. This is a connected counterexample to the converse of Proposition~\ref{prop:node-to-partition}.

For this example, nodes 1 and 2 have fixed directed indegree contribution \(a=3\), fixed directed outdegree contribution \(b=0\), and undirected degree \(k=1\). Their possible degree pairs are
\[
(4,0)\quad\text{and}\quad(3,1).
\]
System B assigns TERM to the first and RELAY to the second. System A assigns TERM to both because the indegree-threshold rule applies.

The five-node enumeration shows that node-wise and partition-wise identifiability can differ even in small connected CPDAGs. It also indicates that the choice of degree-based role function can change the identifiability outcome within the same MEC. The UAV experiments extend the analysis to larger, application-derived topologies.

% ============================================================
\section{Exhaustive study of joint-support geometry}
\label{sec:joint-support-exhaustive}
% ============================================================

We examined the lattice geometry of $X_{uv}(H)$ by exhaustive enumeration of
all connected labeled chordal graphs on three through six vertices. For each
graph, the exact target-pair DP was run for every unordered pair of distinct
vertices. A support is row-convex or column-convex according to the definitions in
Section~\ref{sec:joint-support-geometry}.

\begin{table}[t]
\centering
\caption{Exhaustive joint-support convexity for connected labeled chordal
graphs. Each graph--pair is counted once.}
\label{tab:joint-support-convexity}
\small
\begin{tabular}{rrrrrrr}
\toprule
$n$ & Graphs & Target relation & Pairs & Row-convex & Column-convex & Both \\
\midrule
3 & 4 & Adjacent & 9 & 6 & 6 & 6 \\
3 & 4 & Nonadjacent & 3 & 3 & 3 & 3 \\
4 & 35 & Adjacent & 132 & 84 & 84 & 84 \\
4 & 35 & Nonadjacent & 78 & 78 & 78 & 78 \\
5 & 541 & Adjacent & 3,030 & 1,660 & 1,660 & 1,660 \\
5 & 541 & Nonadjacent & 2,380 & 2,380 & 2,380 & 2,380 \\
6 & 13,302 & Adjacent & 103,365 & 47,070 & 47,070 & 47,070 \\
6 & 13,302 & Nonadjacent & 96,165 & 96,165 & 96,165 & 96,165 \\
\midrule
Total & 13,882 & All & 205,162 & -- & -- & -- \\
Nonadjacent total & -- & Nonadjacent & 98,626 & 98,626 & 98,626 & 98,626 \\
\bottomrule
\end{tabular}
\end{table}

Every one of the 98,626 nonadjacent target pairs is both row- and
column-convex, whereas adjacent targets do not satisfy this property
universally. The experiment processed 13,882 connected labeled chordal
graphs and 205,162 graph--pair instances in 14.374 seconds using the
target-pair DP.

We recorded the row-boundary functions for nonadjacent targets. For a
nonempty row define
\[
L(p)=\min\{q:(p,q)\in X_{uv}(H)\},\qquad
U(p)=\max\{q:(p,q)\in X_{uv}(H)\}.
\]
Across all enumerated nonadjacent pairs, $L(p)$ was nondecreasing. The upper
boundary $U(p)$ was nonincreasing except for 30 cases at $n=5$ and 2,040
cases at $n=6$. The row-length sequence $U(p)-L(p)+1$ was unimodal in every
examined case, while its nonincreasing property failed in exactly the same
2,070 cases in which $U$ was not nonincreasing.

The exhaustive results provide an independent finite validation of
Theorem~\ref{thm:nonadjacent-row-column-convexity} through six vertices.
The two-sided bridge in Theorem~\ref{thm:two-sided-branch-bridge}
ensures that the two target-order contributions meet in every nonempty
fiber. The contrast with adjacent targets is reflected in
Table~\ref{tab:joint-support-convexity}.

\section{Algorithmic Validation and Scaling}
\label{sec:algorithmic-benchmark}
% ============================================================

We benchmark the exact joint-support DP against recursive PEO enumeration
on reconstructed UAV chain components, deterministic and random-growth
$k$-trees, and complete, star, split, and clique-chain graphs.

The recursive baseline branches over simplicial vertices in the current remaining graph, and each complete PEO contributes to all requested target pairs. The DP runs per pair and aggregates states that share the same remaining vertices and recorded counts. A full-permutation PEO
filter serves as an additional correctness oracle on small instances.

Two additional exact baselines are included. A Chandran-style implementation
performs GenPEO Gray-code traversal with adjacent-transposition updates. A
brute-force baseline enumerates all \(2^{|E|}\) edge orientations and
retains those that are acyclic and introduce no unshielded collider. Their
completion rates and support agreement are reported with the corresponding
benchmark results.

The UAV benchmark reconstructs the 90 fixed-seed topologies from the original
configuration and generator, extracts their nontrivial undirected chain
components, and requests all within-component node pairs. This yields 360
components and 7,560 target-pair comparisons. The deterministic synthetic
$k$-tree benchmark uses $n\in\{8,10,12,14,16,18,20\}$ and clique width
$k\in\{1,2,3\}$, with three predetermined target pairs per graph. A further
random-growth $k$-tree benchmark uses 180 instances: ten generated graphs for
each combination of six sizes ($n\in\{8,10,12,14,16,18\}$) and three widths
($k\in\{1,2,3\}$). The random-growth construction generates a reproducible sample of
\(k\)-trees for each size and width.

The adversarial benchmark includes complete graphs, stars, split graphs, and
clique-chain graphs. The first three families expose different forms of
state-space growth, while clique-chain graphs provide a contrasting family
with many PEOs but relatively compact target-specific state spaces. The
fixed adversarial benchmark sweep tests sizes eight through fourteen; the
large clique-chain extension tests sizes sixteen, eighteen, and twenty for star, split, and clique-chain
families. Complete graphs are retained only through size fourteen because
their all-pairs DP cost grows sharply. The memory analysis separately measures
representative size-ten and size-fourteen instances with
\texttt{tracemalloc}.

For each benchmark instance, recursive enumeration, DP, and (where
configured) permutation-oracle outputs are compared as sets. PEO caps and
wall-clock timeouts are recorded as distinct incomplete outcomes.

The recursive supports agreed exactly with the DP on all requested target pairs. The full-permutation oracle was applied to all
360 UAV components and the three eight-vertex synthetic components allowed
by the nine-vertex cutoff, producing 7,569 additional pairwise comparisons,
all in agreement with the DP. The instrumented implementation returned the same supports as the DP on every component. Table~\ref{tab:algorithm-benchmark-validation} lists the coverage and
agreement counts.

\begin{table}[t]
\centering
\caption{Coverage and exact-support agreement in the algorithm benchmark.}
\label{tab:algorithm-benchmark-validation}
\begin{tabular}{lrr}
\toprule
Item & UAV components & Synthetic $k$-trees \\
\midrule
Components & 360 & 21 \\
Requested target pairs & 7,560 & 63 \\
Recursive enumeration completed & 360 & 21 \\
Recursive--DP pair comparisons passed & 7,560 & 63 \\
Permutation-oracle pair comparisons passed & 7,560 & 9 \\
\bottomrule
\end{tabular}
\end{table}

The fixed adversarial and large clique-chain benchmarks likewise showed
exact support agreement on every jointly completed pair. Across the
clique-chain and memory-validation experiments, all 1,977 recorded pair
checks passed.

For the component sizes in the original UAV experiment, the two exact
methods have similar runtimes. Their relative performance varies with
branching (\Cref{tab:uav-algorithm-runtime}).

\begin{table}[t]
\centering
\caption{Median runtime for all requested node pairs in reconstructed UAV
chain components. Speedup is recursive runtime divided by DP runtime.}
\label{tab:uav-algorithm-runtime}
\begin{tabular}{rrrrrr}
\toprule
Branching & Components & Median PEOs & Recursive (ms) & DP (ms) & Speedup \\
\midrule
1 & 120 & 64 & 0.272 & 0.712 & 0.375$\times$ \\
2 & 120 & 316 & 1.259 & 1.205 & 1.038$\times$ \\
3 & 120 & 408 & 1.577 & 1.380 & 1.139$\times$ \\
\bottomrule
\end{tabular}
\end{table}

Across the 360 UAV components, median runtimes are 1.259 ms for recursive
enumeration and 1.205 ms for the all-pairs DP; the component-wise median
recursive-to-DP speedup is 1.034. Enumeration is faster at branching one,
while the DP is near parity at branching two and modestly faster at branching
three. The runtime difference widens as the number of PEO histories grows.

\subsection{Scaling on larger UAV-generated chain components}
\label{subsec:uav-component-scaleup}

To extend the component-size range represented by the original application
benchmark, we used the depth-chain mode of the UAV topology generator,
leaving the fixed six-relays-per-coordinator setting unset. The screening
grid used $n_{\mathrm{coord}}\in\{4,6\}$, branching factors
$\{1,2,3\}$, depths $\{6,8\}$, no backup links, terminal concentration
three, and eight terminal nodes. Ten generated topologies were screened at
each parameter point. The largest chain-component sizes were stable across
the ten generated samples and are reported in
Table~\ref{tab:uav-scaleup-screen}.

\begin{table}[t]
\centering
\caption{Largest chain-component sizes in the expanded UAV topology screen.
Each parameter point contains ten generated topologies.}
\label{tab:uav-scaleup-screen}
\small
\begin{tabular}{rrrrr}
\toprule
$n_{\mathrm{coord}}$ & Branching & Depth & DAG vertices & Largest component \\
\midrule
4 & 1 & 6 & 36 & 7 \\
4 & 1 & 8 & 44 & 9 \\
4 & 2 & 6 & 60 & 13 \\
4 & 2 & 8 & 76 & 17 \\
4 & 3 & 6 & 84 & 19 \\
4 & 3 & 8 & 108 & 25 \\
6 & 1 & 6 & 50 & 7 \\
6 & 1 & 8 & 62 & 9 \\
6 & 2 & 6 & 86 & 13 \\
6 & 2 & 8 & 110 & 17 \\
6 & 3 & 6 & 122 & 19 \\
6 & 3 & 8 & 158 & 25 \\
\bottomrule
\end{tabular}
\end{table}

The expanded generator therefore produces chain components of 13--25
vertices while the complete generated DAGs range from 36 to 158 vertices.
For each coordinator count and each component size, five sampled topologies
produced five distinct DAGs and five distinct CPDAGs. The maximum components
were nevertheless of one unlabelled isomorphism type at each fixed size.
All four component-size classes were trees: the 13- and 17-vertex components
were paths, while the 19- and 25-vertex components had one degree-three
vertex. 

The exact DP was run for every unordered target pair in 40 selected
components, ten at each of the four sizes, giving 6,850 pair computations.
The recursive simplicial-vertex baseline was run with a cap of 1,000,001
search prefixes per component. Table~\ref{tab:uav-scaleup-allpairs} reports
the component-level median runtimes, completion counts, largest observed DP
state counts, and Python allocation peaks.

\begin{table}[t]
\centering
\caption{All-pairs exact-support benchmark on expanded UAV-generated chain
components.}
\label{tab:uav-scaleup-allpairs}
\small
\resizebox{\linewidth}{!}{%
\begin{tabular}{rrrrrrrrr}
\toprule
Component & Components & Target pairs & DP median & Recursive median & Recursive & Support matches & Max DP & Peak allocation \\
size & & & (ms) & (ms) & completed & (pairs) & states & (bytes) \\
\midrule
13 & 10 & 780 & 37.350 & 55.967 & 10/10 & 780/780 & 94 & 26,920 \\
17 & 10 & 1,360 & 122.901 & 1,211.464 & 10/10 & 1,360/1,360 & 156 & 32,000 \\
19 & 10 & 1,710 & 558.152 & 7,160.495 & 0/10 & -- & 409 & 74,008 \\
25 & 10 & 3,000 & 2,392.125 & 10,750.528 & 0/10 & -- & 840 & 161,516 \\
\bottomrule
\end{tabular}%
}
\end{table}

The DP completed all 40 components and all 6,850 target pairs. The recursive
method completed all ten components at sizes 13 and 17, yielding 2,140
pairwise support comparisons; all 2,140 supports agreed exactly with the DP.
At sizes 19 and 25, all ten components at each size reached the prefix cap.
The maximum number of DP states per target pair increased from 94 at size 13
to 840 at size 25, while the largest recorded Python allocation peak
increased from 26,920 to 161,516 bytes. The DP support sets in this benchmark
contained three attainable count pairs per target pair. These measurements
extend the exact application-generated component benchmark beyond the
seven-vertex range of the original 36-node topology experiment.

\subsection{Synthetic chordal graph benchmarks}

The synthetic $k$-tree family isolates component size and clique width from
the UAV generator. The observed recursive-to-DP runtime ratios are shown in
\Cref{tab:synthetic-scaling-speedup}. Each cell is the measured ratio for the
single deterministic graph at that size and width; the three timed runs
within a cell are summarized by their median runtime.

\begin{table}[t]
\centering
\caption{Observed recursive-to-DP runtime ratios on deterministic synthetic
$k$-trees. Values greater than one favor the DP.}
\label{tab:synthetic-scaling-speedup}
\begin{tabular}{rccc}
\toprule
Vertices $n$ & Width 1 & Width 2 & Width 3 \\
\midrule
8  & 2.20$\times$ & 2.29$\times$ & 2.26$\times$ \\
10 & 5.29$\times$ & 3.98$\times$ & 6.55$\times$ \\
12 & 14.28$\times$ & 14.14$\times$ & 15.88$\times$ \\
14 & 33.54$\times$ & 38.68$\times$ & 47.28$\times$ \\
16 & 100.72$\times$ & 112.53$\times$ & 138.29$\times$ \\
18 & 308.54$\times$ & 336.52$\times$ & 420.90$\times$ \\
20 & 922.31$\times$ & 1,107.59$\times$ & 1,228.54$\times$ \\
\bottomrule
\end{tabular}
\end{table}

For the three $n=20$ graphs, the PEO counts are 524,288, 786,432, and
1,572,864 for widths one, two, and three, respectively. The recursive search
visits 1,572,863, 2,228,223, and 4,325,375 prefixes, whereas the DP visits
639, 719, and 961 unique states summed over the three requested pairs.
The recursive runtimes are 1.306 s, 1.839 s, and 3.534 s, compared with
1.416 ms, 1.660 ms, and 2.877 ms for the DP. Over this range, the number of
target-relevant states grows much more slowly than the number of PEO prefixes.

The median Python allocation peaks measured by \texttt{tracemalloc} are
17.46 KiB for recursive enumeration and 21.58 KiB for the DP on UAV
components; on synthetic components they are 27.91 KiB and 33.70 KiB,
respectively. Separate-process RSS was sampled for 12 components at 1 ms intervals.

The random-growth benchmark broadens the deterministic $k$-tree experiment
with ten independently seeded instances for each size--width combination,
for 180 chordal graphs in total. The DP completed all instances. Recursive
PEO enumeration completed all instances through size twelve, but at size
fourteen only six of thirty runs completed (zero at width one, two at width
two, and four at width three); the remaining 24 reached the two-million-PEO
cap. All thirty runs at sizes sixteen and eighteen reached that cap. There
were no recursive wall-clock timeouts. Every dual-completed instance had
identical DP and recursive support sets.

\begin{table}[t]
\centering
\caption{Median all-pairs DP runtime across ten random-growth $k$-tree
instances per size and width.}
\label{tab:random-ktree-dp-runtime}
\begin{tabular}{rccc}
\toprule
Vertices $n$ & Width 1 (ms) & Width 2 (ms) & Width 3 (ms) \\
\midrule
8  & 2.77 & 2.82 & 4.19 \\
10 & 10.78 & 9.36 & 13.06 \\
12 & 39.00 & 41.15 & 42.71 \\
14 & 184.66 & 119.33 & 104.06 \\
16 & 669.01 & 422.81 & 371.84 \\
18 & 2,956.00 & 1,575.00 & 1,253.00 \\
\bottomrule
\end{tabular}
\end{table}

For sizes eight through twelve, recursive enumeration completed all
instances, and the DP became increasingly faster with size. The generator
uses random-growth $k$-tree construction rather than uniform sampling over
labeled $k$-trees. Table~\ref{tab:random-ktree-dp-runtime} lists the median
all-pairs DP runtimes.

\subsection{Chandran-style PEO generation and brute-force orientation enumeration}
\label{subsec:additional-exact-baselines}

We also compared the DP with a Chandran-style GenPEO
implementation on the 32 fixed complete, star, split, and
clique-chain graphs. The DP completed all 32 instances,
whereas the Chandran-style implementation completed 21 and
reached the two-million-PEO cap on 11. All 1,010 target-pair
supports from jointly completed instances agreed exactly. The size-wise completion and pair-check coverage
are shown in \Cref{tab:chandran-fixed-cross-size}.

\begin{table}[H]
\centering
\caption{Chandran-style PEO baseline on the 32 fixed chordal graphs. Pair
checks include only instances completed by both methods.}
\label{tab:chandran-fixed-cross-size}
\begin{tabular}{rrrrrr}
\toprule
$n$ & Instances & DP complete & Chandran complete & PEO caps & Matched pair checks \\
\midrule
8  & 8 & 8 & 8 & 0 & 224/224 \\
10 & 8 & 8 & 7 & 1 & 315/315 \\
12 & 8 & 8 & 3 & 5 & 198/198 \\
14 & 8 & 8 & 3 & 5 & 273/273 \\
\midrule
Total & 32 & 32 & 21 & 11 & 1,010/1,010 \\
\bottomrule
\end{tabular}
\end{table}

On jointly completed cases, the paired medians are 6.14 ms (DP) versus 10.50 ms (Chandran-style) at $n=8$, and 30.82 ms versus 311.48 ms at $n=10$. At $n=12$ and $n=14$, only the three clique-chain instances completed under Chandran-style generation; their paired medians are 12.07 ms versus 10.86 ms and 21.23 ms versus 39.91 ms, respectively.

A repeated random-growth $k$-tree experiment uses five seeds for
each combination of $n\in\{8,10,12\}$ and $k\in\{1,2,3\}$, for 45 graphs.
The DP completes all 45 instances. The Chandran-style baseline completes
44 and reaches the two-million-PEO cap on one instance
($n=12,k=1$). All 2,019 pair checks from completed instances match exactly.
The per-size/width runtime medians are reported in
\Cref{tab:chandran-random-ktree}. The final column is the Chandran/DP runtime ratio; values below one favor
Chandran and values above one favor the DP. Chandran is faster for all three
widths at $n=8$, while the DP is faster at $n=10$ and $n=12$. The $n=12,k=1$ cell contains four rather than five completed pairs because
of the cap.

\begin{table}[H]
\centering
\caption{Paired runtime medians for the Chandran-style baseline and DP on
random-growth $k$-trees. Only dual-completed instances enter each cell.}
\label{tab:chandran-random-ktree}
\begin{tabular}{rrrccc}
\toprule
$n$ & $k$ & Completed & DP median (ms) & Chandran median (ms) & Chandran/DP \\
\midrule
8  & 1 & 5 & 2.225 & 0.949 & 0.43 \\
8  & 2 & 5 & 2.633 & 1.238 & 0.47 \\
8  & 3 & 5 & 4.412 & 2.875 & 0.65 \\
10 & 1 & 5 & 7.670 & 14.422 & 1.88 \\
10 & 2 & 5 & 9.370 & 17.976 & 1.92 \\
10 & 3 & 5 & 11.604 & 18.520 & 1.60 \\
12 & 1 & 4 & 34.838 & 548.776 & 15.75 \\
12 & 2 & 5 & 31.202 & 369.329 & 11.84 \\
12 & 3 & 5 & 29.460 & 208.824 & 7.09 \\
\bottomrule
\end{tabular}
\end{table}

\subsection{Validation of clique-tree initialization and DP-oracle support}
\label{subsec:stage12-validation}

We compared the original and clique-tree-initialized Chandran-style
implementations on all 822 labeled chordal graphs on five vertices. The
comparison generated 38,880 PEOs and covered 8,220 unordered-pair checks
with zero failures. We also tested the generators on larger random-growth
$k$-trees; a 77-instance precheck verified that each inspected 100-PEO
prefix consisted of valid PEOs.

\begin{sloppypar}
We then compared pairwise direction supports from the recursive
and adjacent-transposition generators with the exact target-pair DP.
Across 68 unique instances, 52 completed pair-support coverage and matched
the DP oracle; the other 16 reached their configured enumeration budgets
first. Every observed PEO was valid, and every reported support value
belonged to the DP oracle. For the same 15 $n=14$ random-growth $k$-trees used in the
performance benchmark below, the DP-oracle support audit
initially obtained complete pair-support coverage on one
instance; the remaining 14 reached the two-million-PEO cap.
Two of the original $k=3$ instances, with seeds 20261201
and 20261202, were then rerun with a four-million cap.
After these reruns, complete pair-support coverage was
obtained for three of the 15 instances. Both completed support coverage, with 3,518,281
and 2,327,819 PEOs for the original traversal, respectively, and 3,942,793
and 2,249,269 for the clique-tree initialization. These two cases account for
two of the three completed $n=14$ random instances; they are reruns of the
same graph keys and are not additional graph samples.
\end{sloppypar}

On the same 15 instances, we compared DP runtime with
Chandran-style PEO enumeration. The DP completed all
15 runs in 0.094--0.336 seconds, whereas the
Chandran-style implementation reached its two-million-PEO
output cap on all 15 runs, with attempt times of
5.34--7.80 seconds.

The brute-force orientation baseline is restricted to small
instances. For each undirected edge it enumerates both directions, then
filters assignments by acyclicity and the absence of unshielded colliders.
This direct $2^m$ enumeration completes 16 of 17 instances; the
clique-chain case with $n=10$, parameter three, and $m=24$ requires
$2^{24}=16,777,216$ assignments and is stopped by the five-million cap.
The DP completes all 17 instances. All 486 pair checks from the 16
completed comparisons agree exactly. The family-level completion counts
and median enumeration times are summarized in
\Cref{tab:constraint-orientation-baseline}.

\begin{table}[H]
\centering
\caption{Small-instance brute-force orientation enumeration. Runtime
medians exclude cap-limited cases.}
\label{tab:constraint-orientation-baseline}
\begin{tabular}{lrrrr}
\toprule
Family & Instances & Enumeration complete & Capped & Median time (s) \\
\midrule
Complete & 1 & 1 & 0 & 0.08755 \\
Star & 1 & 1 & 0 & 0.00174 \\
Split & 3 & 3 & 0 & 0.81606 \\
Clique-chain & 3 & 2 & 1 & 0.23072 \\
Random-growth $k$-tree & 9 & 9 & 0 & 0.02462 \\
\midrule
Total & 17 & 16 & 1 & -- \\
\bottomrule
\end{tabular}
\end{table}

\subsection{Three-way all-pairs support benchmark}
\label{subsec:three-way-support-benchmark}

A unified three-way benchmark compared the pair-support DP, recursive
simplicial-vertex PEO enumeration, and Chandran-style PEO generation on 24
fixed chordal instances from four graph families (complete, star, split, and
clique-chain), at $n\in\{8,10,12\}$. Each instance was measured in three repeated executions, with a
two-million-PEO output cap, a 300-second DP timeout, and a 180-second PEO
timeout. For each algorithm--instance pair completing all three runs, we report the
median elapsed time, IQR ($Q_{0.75}-Q_{0.25}$), and P90, using NumPy's default
linear quantile interpolation. 

The DP completed all 24 instances; both PEO methods completed 18 and reached
the two-million-output cap on the remaining six. All three methods produced identical support sets on all 18
instances completed by every method. Completion was 8/8 at $n=8$, 7/8 at $n=10$, and
3/8 at $n=12$.

Across the 24 instances, per-instance DP runtime medians ranged from
0.0015 to 21.84 seconds. For the 18 jointly completed instances, recursive
enumerator medians ranged from 0.0007 to 4.28 seconds and Chandran-style
medians from 0.0005 to 2.61 seconds. Per-instance IQR and P90 summarize variation across graph sizes and
structures. DP was generally faster on the completed complete, star, and
split instances, whereas enumeration was faster on some clique-chain
instances. Chandran-style generation was faster than the
recursive enumerator on the $n=10$ star and split instances. The two PEO
methods emitted identical total PEO counts on every completed instance.

Algorithm-internal work was also recorded.
For DP, the per-instance sums over all unordered vertex pairs of unique states,
transition candidates, and merged transitions are respectively in the ranges
1,092--3,886,080, 1,792--17,842,176, and 728--13,956,162. For the 18 completed
recursive runs, complete PEO counts range from 128 to 725,760, recursive
prefix nodes from 383 to 2,075,050, candidate checks from 502 to 2,335,699,
and valid branches from 382 to 2,075,049. For the 18 completed Chandran runs,
PEO counts likewise range from 128 to 725,760, and pair-support update counts
from 197 to 702,390. Chandran initialization, generator-next, and support-
update times are separately recorded per instance. DP counters aggregate work over all unordered pairs in one execution;
recursive and Chandran counters describe the corresponding completed
enumeration run.

Runtime ordering varies by graph family. Graph hashes based on node and edge
sets show that all 24 instances also occur among the fixed 32 graphs and the
full-support runs; five also appear in the 68-instance DP comparison.

\subsection{Complete, star, split, and clique-chain graphs}

The adversarial benchmark covers 32 complete, star, split, and clique-chain
instances. The DP processed all 32; recursive enumeration completed 21 and
reached the two-million-PEO cap on 11. All 1,010 target-pair supports from
dual-completed instances agreed. Pair coverage is the fraction of expected target-pair comparisons checked
on instances completed by both methods. Table~\ref{tab:stage11b-cross-size} details the completion counts, support
coverage, and DP scaling for this benchmark.

\begin{table}[t]
\centering
\caption{Fixed adversarial benchmark: completion, support coverage, and DP scaling.}
\label{tab:stage11b-cross-size}
\small
\resizebox{\textwidth}{!}{%
\begin{tabular}{rrrrrrrrrr}
\toprule
$n$ & Instances & DP complete & Baseline complete & PEO caps & Pair coverage & Match rate & DP median (s) & DP median states & Baseline median attempt (s) \\
\midrule
8  & 8 & 8/8 & 8/8 & 0 & 100\% & 100\% & 0.006136 & 3,033.5 & 0.010502 \\
10 & 8 & 8/8 & 7/8 & 1 & 87.5\% & 100\% & 0.031474 & 11,741 & 0.346997 \\
12 & 8 & 8/8 & 3/8 & 5 & 37.5\% & 100\% & 0.147762 & 38,319 & 5.372244 \\
14 & 8 & 8/8 & 3/8 & 5 & 37.5\% & 100\% & 0.903813 & 159,837.5 & 5.882722 \\
\midrule
Total & 32 & 32/32 & 21/32 & 11 & 1,010/1,840 & 100\% & -- & -- & -- \\
\bottomrule
\end{tabular}%
}
\end{table}

The coverage decreases at larger sizes because fewer baseline enumerations
complete. The table reports baseline attempt times, including runs that
reached the PEO cap.
The DP median runtime increases by approximately 147 times from $n=8$ to
$n=14$, while its median unique-state count increases by approximately 52.7
times.

\begin{table}[t]
\centering
\caption{Selected results for the fixed adversarial benchmark. A dash indicates
that recursive enumeration did not complete.}
\label{tab:stage11b-adversarial}
\begin{tabular}{llrrr}
\toprule
Family & Instance & DP (ms) & Recursive (ms) & Speedup \\
\midrule
Complete & $n=8$ & 105.7 & 142.1 & 1.34$\times$ \\
Complete & $n=10$ & 1,680.1 & -- & -- \\
Complete & $n=12$ & 20,914.3 & -- & -- \\
Complete & $n=14$ & 241,176.2 & -- & -- \\
Star & $n=8$ & 8.67 & 35.61 & 4.11$\times$ \\
Star & $n=10$ & 70.67 & 3,427.0 & 48.50$\times$ \\
Star & $n=12$ & 532.0 & -- & -- \\
Star & $n=14$ & 3,603.6 & -- & -- \\
\bottomrule
\end{tabular}
\end{table}
Representative Complete and Star instances appear in
Table~\ref{tab:stage11b-adversarial}. Complete graphs expose a severe DP state-space cost: the cumulative number
of unique states across all target pairs grows from 54,656 at $n=8$ to
495,360 at $n=10$, 3,886,080 at $n=12$, and 27,582,464 at $n=14$.
The maximum per-pair unique-state count at $n=14$ is 303,104, consistent
with the exact complete-graph count in
Proposition~\ref{prop:dp-state-bound}. The all-pairs DP runtime reaches
approximately 241 seconds at this size.

For split graphs, at size ten, the DP is faster than the recursive baseline by factors of 12.11 to
24.25 across the three tested clique-core sizes. At size fourteen, the DP
finishes in approximately 1.50--5.30 seconds, while recursive enumeration
reaches its PEO cap. At sizes sixteen and eighteen, the DP still completes
for all three core sizes, but its runtime grows from approximately
4.12--12.69 seconds at size sixteen to 24.79--79.06 seconds at size
eighteen. At size twenty, two split instances complete in 145.15 and 267.01 seconds; the core-size-two instance reaches the 300-second DP timeout. All three recursive runs reach the PEO cap.

The large star family likewise stresses the DP. Its all-pairs runtime grows
from 24.27 seconds at size sixteen to 150.98 seconds at size eighteen; the
size-twenty run reaches the 300-second DP timeout. The cumulative DP unique
state count grows from 3,934,320 at size sixteen to 20,057,076 at size
eighteen. Recursive enumeration reaches the PEO cap at all three sizes.

Clique-chain graphs show a different pattern: recursive enumeration is
faster at sizes eight and ten, whereas the DP is faster from size twelve
onward. All nine large clique-chain instances at sizes sixteen, eighteen,
and twenty completed under both methods, with exact support agreement on
every target pair. The measured recursive-to-DP speedups across both stages are reported in
Table~\ref{tab:adversarial-clique-chain}.

\begin{table}[t]
\centering
\caption{Recursive-to-DP speedups on clique-chain graphs in the fixed adversarial benchmark.}
\label{tab:adversarial-clique-chain}
\begin{tabular}{rccc}
\toprule
Vertices $n$ & Width 1 & Width 2 & Width 3 \\
\midrule
8  & 0.35$\times$ & 0.36$\times$ & 0.37$\times$ \\
10 & 0.63$\times$ & 0.67$\times$ & 0.65$\times$ \\
12 & 1.77$\times$ & 1.62$\times$ & 1.85$\times$ \\
14 & 3.42$\times$ & 3.95$\times$ & 4.99$\times$ \\
16 & 8.87$\times$ & 11.38$\times$ & 14.37$\times$ \\
18 & 27.47$\times$ & 32.35$\times$ & 41.18$\times$ \\
20 & 81.04$\times$ & 99.99$\times$ & 121.26$\times$ \\
\bottomrule
\end{tabular}
\end{table}

At size twenty and width three, recursive enumeration visits 4,325,375
search prefixes and outputs 1,572,864 PEOs, whereas the all-pairs DP visits
62,015 cumulative unique states across the requested pairs. The DP runtime
is approximately 0.175 seconds, compared with 21.17 seconds for recursion.

The large clique-chain extension memory analysis uses \texttt{tracemalloc}
to record peak traced Python allocations. For instances on which both algorithms completed, the
DP peak was larger than the recursive peak in every measured case. At size
ten, the DP and recursive peaks were approximately 265.1 and 38.0 KiB for
the star, 180.8--164.4 and 63.0--102.3 KiB across the three split instances,
and 52.1--93.0 and 44.6--59.0 KiB across the three clique-chain widths.
At size fourteen, the clique-chain peaks were 57.2--152.7 KiB for the DP
and 50.9--108.9 KiB for recursion; both methods completed. For star and
split at size fourteen, the DP completed with traced peaks of approximately
3,129 KiB for star and 528--1,592 KiB across split cores, but recursive
enumeration reached the PEO cap. The memory gap is modest on clique-chain graphs but pronounced on star and
split graphs, whose larger DP state spaces also lead to higher allocation peaks.

\section{UAV Functional Topology Experiments}
\label{sec:uav}
% ============================================================

The experiments combine full-MEC identifiability analysis with MCMC
sampling of consistent extensions. The exact analysis examines invariance of the functional attribute and of
the complete unlabeled functional partition over all DAGs in the MEC
represented by a topology's CPDAG. MCMC sampling measures how much the
unlabeled partition changes between sampled consistent DAG extensions and
which mechanisms account for the observed change.

\subsection{Experimental design}

We retained the original topology generator, generation order,
sample selection, and random seeds for both the exact
identifiability analysis and the repeated MCMC chains. Table~\ref{tab:uav-settings} collects the fixed generation and MCMC
settings.
\begin{table}[t]
\centering
\caption{Fixed UAV topology-generation and MCMC settings.}
\label{tab:uav-settings}
\begin{tabular}{ll}
\toprule
Parameter & Value \\
\midrule
Number of coordinators & \(n_{\mathrm{coord}}=4\) \\
Branching factor & \(1,2,3\) \\
Depth & \(3\) \\
Backup links & Disabled \\
Terminal concentration & \(3\) \\
Number of terminals & \(8\) \\
Relays per coordinator & \(6\) \\
Generated topologies per parameter point & \(200\) \\
Retained topologies per parameter point & First \(30\) \\
Total retained topologies & \(90\) \\
Topology seed & \(20261129\) \\
MCMC chain 1 seed & \(20261130\) \\
MCMC chain 2 seed & \(20261131\) \\
Nominal MCMC sample setting \(K_{\mathrm{mec}}\) & \(50,000\) \\
Burn-in setting & \(10,000\) \\
Nodes per topology & \(36\) \\
\bottomrule
\end{tabular}
\end{table}
The three branching settings each contribute 30 topologies. Each topology has 36 nodes and therefore
\[
\binom{36}{2}=630
\]
unordered node pairs.

\subsection{Partition-gap measures}

For two DAG extensions \(G,G'\), define the labeled node mismatch
\begin{equation}
M_{\mathrm{label}}(G,G')
=
\frac{1}{n}
\sum_{v\in V}
\ind[R_f^G(v)\neq R_f^{G'}(v)].
\label{eq:label-gap}
\end{equation}

This statistic is sensitive to node labels and can report a change when labels are permuted even if the underlying partition is unchanged.
We retain the label-based statistic for comparison with earlier
experiments and use the unlabeled statistic to measure
functional-partition change.
For unlabeled partitions, use the co-membership indicators:
\[
Q_{uv}(G)=\ind[R_f^G(u)=R_f^G(v)].
\]
The unlabeled partition gap is
\begin{equation}
M_{\mathrm{partition}}(G,G')
=
\frac{1}{\binom{n}{2}}
\sum_{u<v}
|Q_{uv}(G)-Q_{uv}(G')|.
\label{eq:partition-gap}
\end{equation}

This is a normalized Hamming distance between the two pairwise co-membership matrices. It is invariant to permutations of the role names.

For each pair \(u,v\), define
\begin{equation}
\mathrm{Split}_{uv}(G,G')
=
\ind[
Q_{uv}(G)=1,\ Q_{uv}(G')=0
],
\label{eq:split-pair}
\end{equation}
and
\begin{equation}
\mathrm{Merge}_{uv}(G,G')
=
\ind[
Q_{uv}(G)=0,\ Q_{uv}(G')=1
].
\label{eq:merge-pair}
\end{equation}

A split separates two nodes that were in the same block, and a merge places two previously separated nodes in the same block.

For binary indicators,
\[
|Q_{uv}(G)-Q_{uv}(G')|
=
\mathrm{Split}_{uv}(G,G')
+
\mathrm{Merge}_{uv}(G,G').
\]
Summing and normalizing gives the exact identity
\begin{equation}
\boxed{
M_{\mathrm{partition}}
=
M_{\mathrm{split}}+M_{\mathrm{merge}}.
}
\label{eq:split-merge-identity}
\end{equation}

In the MCMC experiment, $G$ is the original generating DAG and $G'$
is each sampled consistent extension. The partition gap and its
split/merge contributions are averaged over the retained states.

\subsection{MCMC partition-gap results}

Two independent long-chain runs were conducted using the fixed topology set and the two specified MCMC seeds. The resulting partition-gap summaries are shown in \Cref{tab:partition-gap-branch}.

\begin{table}[t]
\centering
\caption{Unlabeled partition gap by branching factor.}
\label{tab:partition-gap-branch}
\begin{tabular}{rrrr}
\toprule
Branching & Mean partition gap & Standard deviation & Number of topologies \\
\midrule
1 & 0.226996 & 0.001725 & 30 \\
2 & 0.159463 & 0.002021 & 30 \\
3 & 0.159367 & 0.001726 & 30 \\
\bottomrule
\end{tabular}
\end{table}

Across the two chains and the 90 topologies, the reported overall partition-gap summary is
\[
\text{mean}=0.181942,\qquad
\text{SD}=0.031998,\qquad
P_{90}=0.227868.
\]

Table~\ref{tab:partition-gap-chains} reports the chain-specific summaries.
\begin{table}[t]
\centering
\caption{Independent-chain summaries for unlabeled partition gap.}
\label{tab:partition-gap-chains}
\begin{tabular}{lrrr}
\toprule
Chain & Mean & Standard deviation & \(P_{90}\) \\
\midrule
Chain 1 & 0.181827 & 0.031979 & 0.227741 \\
Chain 2 & 0.182058 & 0.032197 & 0.227941 \\
\bottomrule
\end{tabular}
\end{table}
For the studied topology-generation design, the mean partition gap decreases when branching increases from one to two and changes little between branching two and three. This describes the branching response observed across the three controlled
settings.

\begin{table}[t]
\centering
\caption{Mean split and merge contributions to unlabeled partition gap.}
\label{tab:split-merge}
\begin{tabular}{rrrr}
\toprule
Branching & Split & Merge & Total partition gap \\
\midrule
1 & 0.113498 & 0.113498 & 0.226996 \\
2 & 0.113572 & 0.045891 & 0.159463 \\
3 & 0.113500 & 0.045867 & 0.159367 \\
\bottomrule
\end{tabular}
\end{table}

The split contribution remains nearly constant across the three branching settings, whereas the merge contribution decreases from branching one to two and then remains nearly unchanged. Table~\ref{tab:split-merge} gives
the mean split and merge contributions. The topology-paired analysis below quantifies this difference within each topology.

We checked the CPDAGs constructed from the 90 generated UAV DAGs. Each case was checked for preservation of the original DAG skeleton,
agreement of compelled arrows with the generating DAG, preservation of all
unshielded colliders, acyclicity of the directed part, and chordality of
every undirected chain component. All 90 cases passed every check.
For each generating DAG, the induced single-node and pairwise direction
counts lie in the corresponding exact supports.

\subsection{Exact MEC identifiability}
For each topology, we construct its CPDAG and use exact single-node and pairwise direction supports to evaluate both role systems. The resulting
identifiability classification is tabulated in
Table~\ref{tab:uav-exact}.
\begin{table}[t]
\centering
\caption{Exact MEC identifiability results for the 90 UAV topologies.}
\label{tab:uav-exact}
\small
\setlength{\tabcolsep}{4pt}
\begin{tabular}{rrrrrr}
\toprule
Branching &
Topologies &
\shortstack{A: all-node\\stable} &
\shortstack{A: partition\\stable} &
\shortstack{B: all-node\\stable} &
\shortstack{B: partition\\stable} \\
\midrule
1 & 30 & 0 & 0 & 0 & 0 \\
2 & 30 & 0 & 0 & 0 & 0 \\
3 & 30 & 0 & 0 & 0 & 0 \\
\midrule
Total & 90 & 0 & 0 & 0 & 0 \\
\bottomrule
\end{tabular}
\end{table}
None of the 90 topologies has a fully identifiable node-attribute assignment
or a fully identifiable unlabeled functional partition under either role
system.

The local stability summaries in \Cref{tab:uav-local-stability} quantify the fraction of nodes and node pairs whose attributes or co-membership relations are invariant across the MEC.
\begin{table}[t]
\centering
\caption{Local stability summaries from exact MEC support analysis.}
\label{tab:uav-local-stability}
\small
\setlength{\tabcolsep}{4pt}
\begin{tabular}{rrrrr}
\toprule
Branching &
\shortstack{Mean node\\stability (A/B)} &
\shortstack{Mean pair\\stability (A)} &
\shortstack{Mean pair\\stability (B)} &
\shortstack{Mean maximum\\component size} \\
\midrule
1 & 0.222222 & 0.400000 & 0.400000 & 7 \\
2 & 0.222222 & 0.387302 & 0.387302 & 7 \\
3 & 0.222222 & 0.387302 & 0.387302 & 7 \\
\bottomrule
\end{tabular}
\end{table}
Pair stability is computed over the 630 unordered pairs in each
36-node topology. Its mean is approximately 0.39--0.40,
compared with approximately eight stable node attributes per
topology. Thus, substantial local invariance coexists with
global partition instability.

Each 36-node topology has four nontrivial chain components of size seven and eight singleton components.
Across the 90 topologies, this gives 360 nontrivial components and
720 singleton components.

Each topology has $\binom{36}{2}=630$ unordered node pairs, giving 56,700
pairwise co-membership tests over the full experiment. Of these, 84 pairs per
topology (four size-seven components, each contributing $\binom{7}{2}=21$
pairs) lie within a common nontrivial component. The resulting 7,560
within-component pairs are evaluated by the joint direction-support DP.
By Lemma~\ref{lem:component-factorization}, the remaining 49,140
cross-component pairs are handled by exact Cartesian factorization of
the two marginal supports, so no joint elimination DP is needed for
them. In addition, 3,240
single-node marginal supports are computed across the 90 topologies.

For the within-component pair computations, the recorded pair-level DP
state counts have median 43, 90th percentile 47, and maximum 47. Summing
across all target pairs within a size-seven component gives a median of 903,
a 90th percentile of 987, and a maximum of 987 unique states per component.
The exact-identifiability run takes approximately 1.21 seconds for all 90
topologies, including topology generation, CPDAG construction, exact support
analysis, and output writing.

\subsection{Within- and cross-component partition instability}
\label{subsec:uav-instability-decomposition}

We decomposed exact pairwise co-membership instability
according to whether the two vertices lie in the same
undirected chain component or in different components.
A pair is unstable when its exact co-membership support
contains both zero and one.

The analysis covers the original 90-topology family and an expanded family
of 40 topologies across eight parameter cells
($n_{\mathrm{coord}}\in\{4,6\}$,
$(b,d)\in\{(2,6),(2,8),(3,6),(3,8)\}$),
with five generated topologies per cell. The node and pairwise
co-membership supports of these topologies are computed exactly
over their corresponding MECs. For every
generating DAG, its role vector belongs to the corresponding
exact node support.

\begin{table}[t]
\centering
\caption{Exact pairwise partition-instability decomposition in the original
and expanded UAV topology families.}
\label{tab:uav-instability-decomposition}
\small
\begin{tabular}{llrrrr}
\toprule
Family & Pair scope & Total pairs & Unstable pairs & Rate & Share of unstable \\
\midrule
Original 90 & Within & 7,560 & 6,120 & 80.95\% & 17.74\% \\
Original 90 & Cross & 49,140 & 28,380 & 57.75\% & 82.26\% \\
Expanded 40 & Within & 34,250 & 27,954 & 81.62\% & 15.32\% \\
Expanded 40 & Cross & 182,340 & 154,556 & 84.76\% & 84.68\% \\
\bottomrule
\end{tabular}
\end{table}

Across all pairs, the instability rate is $34,500/56,700=60.85\%$ in the
original family and $182,510/216,590=84.27\%$ in the expanded family. The
within-component rate changes only slightly (80.95\% to 81.62\%), whereas
the cross-component rate rises from 57.75\% to 84.76\%. Cross-component
pairs account for most unstable pairs in both families, and their share
increases from 82.26\% to 84.68\%.

For the expanded family, we also stratified both pair scopes by maximum chain-component size. The 40 topologies divide evenly among sizes 13, 17, 19, and 25, with ten
topologies per size (Table~\ref{tab:uav-instability-by-size}).

\begin{table}[t]
\centering
\caption{Expanded UAV instability stratified by maximum chain-component
size. Both within- and cross-component pairs use the same topology-level
stratification variable.}
\label{tab:uav-instability-by-size}
\small
\begin{tabular}{rlrrr}
\toprule
Maximum size & Scope & Total pairs & Unstable pairs & Rate \\
\midrule
13 & Within & 3,900 & 3,118 & 79.95\% \\
13 & Cross & 23,225 & 18,297 & 78.78\% \\
17 & Within & 6,800 & 5,714 & 84.03\% \\
17 & Cross & 37,425 & 30,913 & 82.60\% \\
19 & Within & 8,550 & 6,722 & 78.62\% \\
19 & Cross & 45,785 & 38,793 & 84.73\% \\
25 & Within & 15,000 & 12,400 & 82.67\% \\
25 & Cross & 75,905 & 66,553 & 87.68\% \\
\bottomrule
\end{tabular}
\end{table}

Cross-component instability increases across these four size
strata, from 78.78\% to 87.68\%. Within-component rates range
from 78.62\% to 84.03\% and do not vary monotonically.
Because component size varies together with other generator
parameters, this trend is descriptive rather than a causal
estimate of the effect of component size. The exact A/B
co-membership instability counts coincide in all 40 expanded
topologies, as in the original 90-topology baseline.

An independent replication assessed the within- versus cross-component
contrast using a mildly heterogeneous terminal-degree configuration
with terminal-degree sequence $(2,2,2,3,3,4,4,4)$. The replication
used ten seed bases, from 20261220 to 20261229. For each seed and
each branching factor in $\{1,2,3\}$, 30 topologies were generated,
yielding 300 topologies per branching factor and 900 topologies in
total. For each topology and each role system, we computed the
fraction of unstable pairs separately within and across chain
components. Table~\ref{tab:uav-within-cross-replication} presents
means and standard deviations across topologies, so the unit of
replication is the topology, not an individual vertex pair.
\begin{table}[t]
\centering
\caption{Within- and cross-component pair-instability rates in the
900-topology independent replication. Entries are topology-level means and
standard deviations.}
\label{tab:uav-within-cross-replication}
\small
\resizebox{\linewidth}{!}{%
\begin{tabular}{llrrrrrr}
\toprule
System & Branching & $n$ & Within mean (SD) & Cross mean (SD) & Difference mean (SD) & Median difference & Within $>$ cross \\
\midrule
A & 1 & 300 & 0.7234 (0.0164) & 0.6168 (0.0356) & 0.1065 (0.0195) & 0.1172 & 300/300 \\
A & 2 & 300 & 0.9987 (0.0036) & 0.5526 (0.0330) & 0.4462 (0.0360) & 0.4615 & 300/300 \\
A & 3 & 300 & 0.9989 (0.0036) & 0.5497 (0.0316) & 0.4492 (0.0349) & 0.4615 & 300/300 \\
B & 1 & 300 & 0.7198 (0.0100) & 0.6127 (0.0284) & 0.1072 (0.0185) & 0.1172 & 300/300 \\
B & 2 & 300 & 0.9987 (0.0036) & 0.5498 (0.0266) & 0.4489 (0.0298) & 0.4615 & 300/300 \\
B & 3 & 300 & 0.9989 (0.0036) & 0.5476 (0.0260) & 0.4513 (0.0294) & 0.4615 & 300/300 \\
\bottomrule
\end{tabular}%
}
\end{table}
The mean topology-level difference across the three branching strata is
0.3340 for system A and 0.3358 for system B. Within-component instability
exceeds cross-component instability in all 900 topologies. The difference is
larger at branching two and three than at branching one, although branching
varies together with other topology features in the generator.

Across the 90 original topologies, the 3,240 node-level
assignments agree under role systems A and B. The systems
can differ only when
\[
d_{\mathrm{in}}\geq2,\qquad d_{\mathrm{out}}\geq1.
\]
This configuration occurs in none of the generating DAGs,
and no supported value in the complete marginal attribute
supports distinguishes the two systems. Consequently, both
systems induce identical node-role assignments, partitions,
co-membership indicators, and split/merge summaries.
The exhaustive five-node MEC study includes structures
on which the role definitions diverge.

The merge contribution can also be broken down by role pair. For branching
factors 1, 2, and 3, the mean merge gaps are 0.744830, 0.015161, and
0.015338 for COORD--RELAY pairs, and 0, 0.857996, and 0.856998 for
COORD--TERM pairs. These gaps are normalized within each role-pair
category, whereas the overall split/merge rates in
\Cref{tab:split-merge} are normalized over all pairs.

% ============================================================
\subsection{Sampling diagnostics for MEC extensions}
\label{sec:mcmc}
% ============================================================

The MCMC experiment samples DAG extensions by lazy covered-edge reversals.
An edge $u\to v$ is covered when
$\Pa(v)=\Pa(u)\cup\{u\}$. Covered reversals preserve Markov equivalence;
MEC connectivity under these reversals and the symmetric proposal rule imply
a uniform stationary distribution over DAGs in the MEC. For each of the 90
fixed topologies, two independent chains (seeds $20261130$ and $20261131$)
used 10,000 burn-in steps and retained 50,000 post-burn-in states.

The MCMC traces are consistent with the exact support: all 6,480 node-chain alignment records assign zero sampled mass outside the exact single-node support, and observed node-level classifications agree with the exact classifications under both role systems.

The mean total-variation distances between the two chains' empirical
node-direction distributions were 0.02132, 0.01990, and 0.01697 for
branching factors one, two, and three, respectively (corresponding medians
0.01398, 0.01439, and 0.01148; 90th percentiles 0.05339, 0.04982, and
0.04228).

For the legacy topology-level field \texttt{gap}, the chain means were
0.190149 versus 0.190710, 0.190429 versus 0.190903, and 0.190567 versus
0.190321 for branching factors one, two, and three. The paired mean
 differences (chain 2 minus chain 1) were 0.000561, 0.000474, and
$-0.000245$, with 95\% confidence intervals
$[-0.000361,0.001448]$, $[-0.001293,0.002232]$, and
$[-0.001464,0.000974]$, respectively. All contain zero. The corresponding topology-wise correlations were 0.111, $-0.186$, and
0.238, indicating weak correspondence between individual topologies despite
the close aggregate means.

Effective sample sizes were recomputed from the 50,000-state traces using
initial-positive-sequence truncation. Constant traces were assigned
undefined ESS. The topology-level median ESS values (10th--90th percentile ranges) are
shown in Table~\ref{tab:ess-topology}, and Table~\ref{tab:ess-node}
reports the node-level summaries.

\begin{table}[t]
\centering
\caption{Trace-recomputed topology-level ESS: median [10th, 90th percentile]
across 30 topologies.}
\label{tab:ess-topology}
\begin{tabular}{llrr}
\toprule
Chain & Branching & Gap/COORD/RELAY & Partition \\
\midrule
Chain 1 & 1 & 386.60 [319.01, 478.56] & 394.70 [327.64, 482.50] \\
Chain 1 & 2 & 220.17 [180.82, 275.78] & 222.88 [179.26, 280.30] \\
Chain 1 & 3 & 236.81 [202.30, 294.92] & 243.27 [204.51, 294.84] \\
Chain 2 & 1 & 416.95 [330.13, 456.22] & 426.84 [343.57, 467.00] \\
Chain 2 & 2 & 222.12 [183.07, 274.27] & 222.36 [182.71, 281.34] \\
Chain 2 & 3 & 251.81 [214.10, 292.12] & 253.16 [213.86, 300.89] \\
\bottomrule
\end{tabular}
\end{table}

\begin{table}[t]
\centering
\caption{Trace-recomputed node-level ESS: median [10th, 90th percentile]
among nonconstant traces. Each group contains 840 nonconstant and 240
constant TERM-node traces.}
\label{tab:ess-node}
\begin{tabular}{llrr}
\toprule
Chain & Branching & Valid $n$ & Node ESS \\
\midrule
Chain 1 & 1 & 840 & 277.26 [133.73, 456.07] \\
Chain 1 & 2 & 840 & 255.14 [161.19, 698.88] \\
Chain 1 & 3 & 840 & 269.05 [150.81, 940.42] \\
Chain 2 & 1 & 840 & 287.68 [132.07, 454.67] \\
Chain 2 & 2 & 840 & 255.38 [151.94, 706.02] \\
Chain 2 & 3 & 840 & 275.39 [162.33, 977.38] \\
\bottomrule
\end{tabular}
\end{table}

In this topology family, $\operatorname{coord}_t=6\operatorname{relay}_t$
and $\operatorname{term}_t=0$ at every iteration. The gap, COORD, and RELAY
traces therefore differ only by linear rescaling and have identical ESS. Of
the 6,480 node-chain traces, 5,040 are nonconstant and have finite ESS; the
remaining 1,440 are constant TERM-node traces (eight per topology and chain).
All 180 topology-level TERM traces are also constant.

For the primary unlabeled partition-mismatch trace, rank-normalized and
folded rank-normalized split-$\widehat R$ were computed for each topology.
Table~\ref{tab:partition-rhat} summarizes the maximum of the two statistics.

\begin{table}[t]
\centering
\caption{Rank-normalized split-$\widehat R$ for the partition-mismatch trace.}
\label{tab:partition-rhat}
\begin{tabular}{rrrrrr}
\toprule
Branching & $n$ & Median & 90th percentile & Maximum & Count $>1.01$ \\
\midrule
1 & 30 & 1.00199 & 1.00608 & 1.00783 & 0 \\
2 & 30 & 1.00372 & 1.01196 & 1.01503 & 5 \\
3 & 30 & 1.00266 & 1.00665 & 1.01231 & 1 \\
\bottomrule
\end{tabular}
\end{table}

Table~\ref{tab:split-merge-paired} reports a topology-paired comparison of
whether the split--merge difference is systematic across topologies.
For each topology, the two chain-specific split and merge estimates were
averaged, and the difference
$D_t=M_{\mathrm{split},t}-M_{\mathrm{merge},t}$ was analyzed across the 30
topologies in each branching condition. Percentile bootstrap intervals
used 200,000 resamples (seed 20261127), alongside exact two-sided paired
sign tests.

\begin{table}[t]
\centering
\caption{Topology-paired split-minus-merge comparison.}
\label{tab:split-merge-paired}
\small
\begin{tabular}{rrrrrr}
\toprule
Branching & Mean split & Mean merge & Difference & 95\% bootstrap CI & Exact $p$ \\
\midrule
1 & 0.113498 & 0.113498 & 0.000000 & [0.000000, 0.000000] & 1 \\
2 & 0.113572 & 0.045891 & 0.067681 & [0.067472, 0.067889] & $1.86\times10^{-9}$ \\
3 & 0.113500 & 0.045867 & 0.067632 & [0.067413, 0.067852] & $1.86\times10^{-9}$ \\
\bottomrule
\end{tabular}
\end{table}

All 30 paired differences are zero at branching one. At branchings two and
three, all 30 are positive; Holm-adjusted $p=5.59\times10^{-9}$ in each
case. Within this topology family, split and merge contributions therefore
coincide at branching one, while split contributions exceed merge
contributions at branchings two and three.

\section{Discussion and Conclusion}
\label{sec:discussion}
% ============================================================

This paper establishes the lattice geometry of joint direction-count
supports in chordal graphs and derives exact identifiability criteria from
it. For nonadjacent targets in a chordal graph, the joint support is
row-convex and column-convex, and it is 4-connected in the integer
lattice. The arbitrary forbidden-set projection theorem supplies the
interval structure behind the branch analysis, and the two-sided bridge
forces the two target-order branches to intersect in every nonempty fiber.
Marginal supports determine node-attribute invariance, and joint supports
determine pairwise co-membership invariance, which is equivalent to
identifiability of the unlabeled partition. We develop and prove the
correctness of an exact target-pair PEO dynamic program that aggregates
histories with shared remaining vertices and recorded target counts to
obtain the joint support; its number of reachable states is
$\Theta(2^m m^2)$ in the worst case, and this bound is tight.

Joint support also captures dependencies that marginal supports cannot
represent. Two attribute values may each be attainable while their joint
occurrence is impossible in any consistent extension. This distinction
matters for partition identifiability, which depends on pairwise equality
rather than on individual values. Node attributes can therefore vary while
the induced partition remains unchanged, and marginal information alone
can misjudge co-membership.

The computational results show that the benefit of state aggregation
depends on graph structure. When many elimination histories lead to the
same remaining graph and target counts, the DP avoids the cost of
processing those histories separately. Other graph families produce much
larger state spaces, so the worst-case bound need not reflect
instance-level performance. Exact MEC analysis and MCMC sampling serve
distinct purposes: exact supports describe all attainable outcomes, while
sampling characterizes variation along the chosen extension process.

Several directions remain open. For restricted chordal classes such as
clique chains and bounded-separator graphs, deriving sharper
reachable-state bounds and exploiting their structural properties may
yield more efficient specialized algorithms. For target sets of arbitrary
size, it remains open whether higher-dimensional coordinate fibers are
intervals. Adjacent target pairs require a characterization of graph
conditions that guarantee row- and column-convexity, which would clarify
the boundary between convex and nonconvex joint supports; a finer analysis
of local boundary increments may further establish stronger stepwise
regularity.

The UAV experiments show that local attribute stability does not imply
global partition identifiability. Even when some node attributes and
pairwise co-membership relations stay invariant across the MEC, the
complete functional partition can still vary. Partition instability can
involve vertices within a chain component and vertices in different chain
components, so the stability of the complete functional partition is not
determined by local component structure alone. An independent replication
over 900 topologies confirmed that within-component instability exceeded
cross-component instability in every topology, for both role systems.

Future UAV studies could systematically vary coordinator count, branching,
depth, and component size to quantify their individual and combined effects
on functional-partition stability. Further MCMC analysis could incorporate
topology-level observables to characterize how structural variation relates
to partition instability.

\end{document}